\documentclass[journal, twocolumn, a4paper]{IEEEtran}
\usepackage[utf8]{inputenc}
\makeatletter

\newcommand{\Rmnum}[1]{\expandafter\@slowromancap\romannumeral #1@}
\makeatother
\usepackage{url}
\usepackage{amsmath}

\usepackage{amsmath,bm}
\usepackage{amssymb}
\usepackage{extarrows}
\usepackage{algorithm}
\usepackage{graphicx} 
\usepackage{epstopdf}
\usepackage{amsthm}
\usepackage{multirow}
\usepackage{algpseudocode}
\usepackage{multicol}
\usepackage{color}
 \usepackage{cite}
\usepackage{setspace} 
\usepackage{caption}
\usepackage{subcaption}
\usepackage{subfig}
\usepackage{makecell}
\usepackage{stfloats}
\newcommand\blfootnote[1]{%
  \begingroup
  \renewcommand\thefootnote{}\footnote{#1}%
  \addtocounter{footnote}{-1}%
  \endgroup
}
\makeatletter

\renewenvironment{proof}{{\bf \it{Proof:} }}{\hfill $\Box$ \\}

\theoremstyle{plain}
\newtheorem{theorem}{Theorem}
\newtheorem{lemma}{Lemma}
\newtheorem{assumption}{Assumption}
\newtheorem{proposition}{Proposition}

\algdef{SE}[DOWHILE]{Do}{doWhile}{\algorithmicdo}[1]{\algorithmicwhile\ #1}%
\begin{document}
\include{com.tex}

\title{Achieving High Shaping Gain for MIMO-OFDM via Per-Layer Random Multiplexing with Compression}
\author{Jie Yang,  ~\IEEEmembership{Graduate Student Member, ~IEEE},
Wanchen Hu,  ~\IEEEmembership{Graduate Student Member, ~IEEE},
Yi Song, \\
Shuangyang Li,~\IEEEmembership{Member,~IEEE},
Burak Çakmak, 
Lei  Liu, ~\IEEEmembership{Senior Member,~IEEE},
Xin Wang,~\IEEEmembership{Fellow,~IEEE}, 
and Giuseppe Caire,~\IEEEmembership{Fellow,~IEEE}
}

\maketitle
\blfootnote{
Part of this paper has been presented at IEEE Globecom 2026~\cite{yang2026spectralefficient}.\\
\indent J. Yang, W. Hu, and X. Wang are with the College of Future Information Technology, Fudan University, Shanghai, China (E-mails: \{yangjie23, huwc23\}@m.fudan.edu.cn, \{  xwang11\}@fudan.edu.cn). \\
\indent Y. Song, S. Li, B. Çakmak, and G. Caire
are with Communications and Information Theory Group (CommIT), Technische Universit{\"a}t Berlin, 10587 Berlin, Germany (E-mails:\{yi.song, shuangyang.li, burak.cakmak, caire\}@tu-berlin.de).\\
\indent Lei Liu is with Zhejiang Provincial Key Laboratory of Multi-Modal
Communication Networks and Intelligent Information Processing, College
of Information Science and Electronic Engineering, Zhejiang University,
Hangzhou 310007, China (E-mail: lei\_liu@zju.edu.cn).
}
\begin{abstract}
This paper investigates per-layer random multiplexing (RM) for multiple-input multiple-output orthogonal frequency division multiplexing (MIMO-OFDM) systems to achieve shaping gain and enhanced spectral efficiency (SE) while using standard equispaced and finite QAM alphabets without probabilistic or geometric shaping. The proposed layered RM introduces a \textit{compression factor} as an additional design variable to adjust the number of modulation symbols on each spatial layer alongside the modulation and coding scheme (MCS). Moreover, its layered structure enables a low-complexity orthogonal approximate message passing (OAMP) detector, whose linear equalization reduces to diagonal operations in the eigen-domain, avoiding large matrix inversions. 
We provide a thorough performance evaluation based on the replica-symmetric (RS) analysis, which characterizes the system performance by a set of fixed-point equations. We highlight the existence of multiple fixed-points and derive the analytical upper bounds on the corresponding mutual information gap and the critical compression factor that introduces the \textit{phase transition}. Based on our analysis, joint compression and MCS optimization is proposed under both instantaneous channel and statistical channels, under given predicted block error rate (BLER) constraints. 
Our numerical results demonstrate a significant shaping gain achieved by using small constellations and well-optimized compression factor, which goes beyond the state-of-the-art results obtained by rate-compatible 5G MCS over a large range of SEs.
\end{abstract}


%
\IEEEpeerreviewmaketitle

\section{Introduction}

Single user multiple-input multiple-output orthogonal frequency division multiplexing (MIMO-OFDM) remains a fundamental transmission framework due to its ability to efficiently combat frequency-selective fading while supporting high-throughput communications \cite{tseFundamentalsWirelessCommunications}. With fixed bandwidth and spatial resources, a key challenge is to improve spectral efficiency (SE) with finite-alphabet inputs and practical receivers. In particular, conventional standard equispaced and finite-alphabet constellations suffer from an inherent shaping loss relative to the Gaussian-input capacity. Previous studies have addressed this gap through various transceiver optimization and constellation shaping designs.

From the transmitter perspective, singular value decomposition (SVD)-based spatial precoding with optimal power allocation achieves the Gaussian-input capacity of a MIMO channel with perfect channel state information (CSI) \cite{telatar1999capacity}. For practical finite-alphabet inputs, allocating power and information rates according to subchannel quality is important for reducing the gap between achievable rate and the Gaussian-input capacity \cite{lozano2006optimum,perezcruz2010mimo}. Adaptive bit allocation adjusts the number of modulation bits across spatial layers and subcarriers \cite{chow1995practical,tseFundamentalsWirelessCommunications}. However, adapting each subchannel individually can incur substantial signaling overhead \cite{bartolome2007practical}. Alternatively, per-layer rate adaptation reduces this burden by assigning a modulation and coding scheme (MCS) to each spatial layer and retaining a common configuration across its subcarriers. The unequal modulation (UEQM) mechanism introduced in IEEE 802.11bn allows different spatial layers to employ different modulation orders \cite{wifi8}. Nevertheless, under the conventional one-symbol-per-subcarrier mapping with uniform constellations, the available transmission rates are limited by the supported MCSs, and the shaping loss relative to the Gaussian-input capacity remains. To recover this shaping loss, probabilistic shaping (PS) \cite{bocherer2015bandwidth,schulte2016constant} and geometric shaping (GS) \cite{steiner2017comparison} have been widely studied. However, PS typically relies on distribution matchers, such as constant composition distribution matching (CCDM), which incur finite-length rate loss, serial implementation complexity, and tight coupling with systematic channel coding \cite{schulte2016constant,fehenberger2019multiset}. Meanwhile, GS optimizes signal-to-noise ratio (SNR)-dependent non-uniform constellations, which complicates constellation storage and increases two-dimensional demapping complexity at the receiver \cite{steiner2017comparison}.

From the receiver perspective, maximum likelihood (ML) and maximum a posteriori (MAP) detection provide optimal detection performance, but the computational complexity can become prohibitive in high-dimensional systems. Recent advances in iterative signal recovery algorithms, including approximate message passing (AMP) \cite{donoho2009message,donoho2010message}, orthogonal AMP (OAMP) \cite{maOrthogonalAMP2017b}, vector AMP (VAMP) \cite{ranganVectorApproximateMessage2019a}, and memory AMP (MAMP) \cite{liuMemoryAMP2022}, offer low-complexity alternatives for signal detection in  high-dimensional systems. The asymptotic performance of these iterative algorithms is often characterized by the state evolution, which demonstrates Bayes-optimal estimation performance. However, the state evolution can deviate from the actual performance unless certain conditions on the channel matrix are met, such as independent and identically distributed (i.i.d.) entries or right-unitary invariance, which unfortunately, are not necessarily satisfied over practical wireless channels. To address this issue, random multiplexing (RM) \cite{liuRandomMultiplexing2026} and interleave frequency division multiplexing (IFDM) \cite{chiInterleaveFrequencyDivision2024} introduce random transformations at the transmitter so that 
the state evolution becomes exact when OAMP is applied to the equivalent channel matrix.
Randomized transformations have also been employed in capacity-region-achieving sparse regression codes \cite{yan2026capacity}. Applying a single large transformation across multiple domains can be, however, costly to implement in some practical systems, and therefore some approximation schemes have also been proposed~\cite{liuInterleavedBlockSparseTransform2025}.

Joint transceiver design under finite-alphabet signaling and practical detection constraints, including bit-interleaved coded modulation (BICM)-based precoding and detection optimization, has also been extensively investigated \cite{yang2025achievable,yang2026complexity}. In practical communication systems, channel code structures are typically specified by standards, and rate adaptation is performed by selecting from a predefined set of MCSs.
These designs generally assume a fixed mapping between modulation symbols and transmission resources. In addition to adjusting the number of information bits per symbol, one can adjust the number of modulation symbols mapped onto the same transmission resources via linear compression. Unlike PS and GS, which require distribution matchers or non-uniform constellations, superposing standard uniform modulation symbols reshapes the equivalent transmit signal distribution toward a Gaussian profile, thereby achieving high shaping gain and narrowing the gap to the Gaussian-input capacity.

In this paper, we propose a novel way to achieve high shaping gain for MIMO-OFDM based on per-layer RM with compression, which is highly compatible with the existing MIMO-OFDM based on SVD precoding and does not require sophisticated constellation shaping. Particularly, we apply frequency-domain RM to each spatial layer of an SVD-based MIMO-OFDM system. Specifically, on the $i$-th layer, a Haar-distributed row-semi-unitary matrix $\boldsymbol{\Gamma}_i\in\mathbb{C}^{N_f\times N_i}$ maps $N_i$ modulation symbols onto $N_f$ subcarriers. By adjusting the compression factor $\beta_i=N_f/N_i\in(0,1]$, we can adjust the number of input modulation symbols without changing the average transmit power. The proposed scheme retains the standardized channel coding structure and introduces the compression factor as an additional degree of freedom for rate adaptation. In contrast to the conventional per-layer rate adaptation adjusting only the modulation order and coding rate, the proposed layered RM additionally adjusts the compression factor, extending the range of transmission rates supported by a given MCS set. More importantly, transmitting more lower-order uniform modulation symbols over the same subcarriers ($\beta_i<1$) yields a more Gaussian-like transmit signal, naturally achieving high shaping gain and narrowing the gap to the Gaussian-input capacity without requiring distribution matchers or non-uniform constellations. It also allows different combinations of modulation order, coding rate, and compression factor to achieve the same transmission rate, which can improve decoding reliability at a given transmission rate.

The main contributions of this paper are summarized as follows.
\begin{itemize}
    \item \textbf{Layered RM-MIMO-OFDM:} We develop a layered RM-MIMO-OFDM system that allows independent compression factor and MCS adaptation on each spatial layer to achieve high shaping gain. This frequency-domain RM adjusts the number of uniform modulation symbols without changing the allocated average transmit power, naturally achieving high shaping gain while enabling linear complexity detectors based on OAMP.

\item \textbf{Performance Analysis based on RS method:} We ap-
ply the replica-symmetric (RS) method to study the constrained MI for a
given channel matrix, which characterizes the constrained MI as the global minimum of a variational objective, refereed to as the \emph{RS potential}, over its set of stationary points (also called fixed points). These fixed-point equations correspond to a decoupled ISI-free channel with residual interference. When the fixed point is unique, OAMP converges to it and attains the RS MI; when multiple fixed points with distinct RS potentials coexist, however, OAMP converges to an algorithmic fixed point that may not achieve the RS MI, creating an RS potential gap. We show that within the multi-fixed-point regime, this gap is nondecreasing with $\beta$ along a fixed-point branch until $\beta$ crosses a critical threshold $\beta_c$, triggering a \textit{phase transition} in which the effective SNR of the decoupled channel jumps sharply. Furthermore, we derive analytical upper bounds on the gap in terms of the effective SNR at the OAMP fixed point, proving that the gap vanishes as the effective SNR approaches its upper bound.
    
    \item \textbf{Rate adaptation under given channel conditions:} We provide an optimization method for jointly adapting compression factor and MCS of each spatial layer based on their impacts on the state evolution to maximize the achievable SE subject to per-layer block error rate (BLER) constraints when the channel matrix is known. 
    We further extend this optimization to general fading channels with known channel statistics. Particularly, we derive the critical compression factor under given distribution of the channel eigenvalues and test it over i.i.d. Rayleigh fading channels, where a close match is also observed. Our numerical results validate the theoretical analysis and demonstrate substantial shaping gains achieved by the optimized combination of compression factor and MCS. Under given instantaneous channel matrix, the proposed scheme significantly narrows the gap between the achievable SE and the Gaussian-input capacity. More importantly, even with only the statistical channel information, joint compression and MCS adaptation achieves even more than $5$ dB SNR gain at the same SE and BLER target compared with conventional SVD based MIMO-OFDM scheme, highlighting its potential for practical fading channel systems.

    
\end{itemize}


The remainder of this paper is organized as follows. Section~II introduces the conventional and layered RM-MIMO-OFDM system models. Section~III derives the RS expression for the constrained MI and relates it to OAMP state evolution. Sections~IV and~V present the theoretical analyses and joint compression factor and MCS designs for instantaneous and statistical channels, respectively. Section~VI provides numerical results, and Section~VII concludes the paper.

\section{System Model and Preliminaries} \label{SEC2}

\begin{figure*}
    \centering
    \includegraphics[width=1\linewidth]{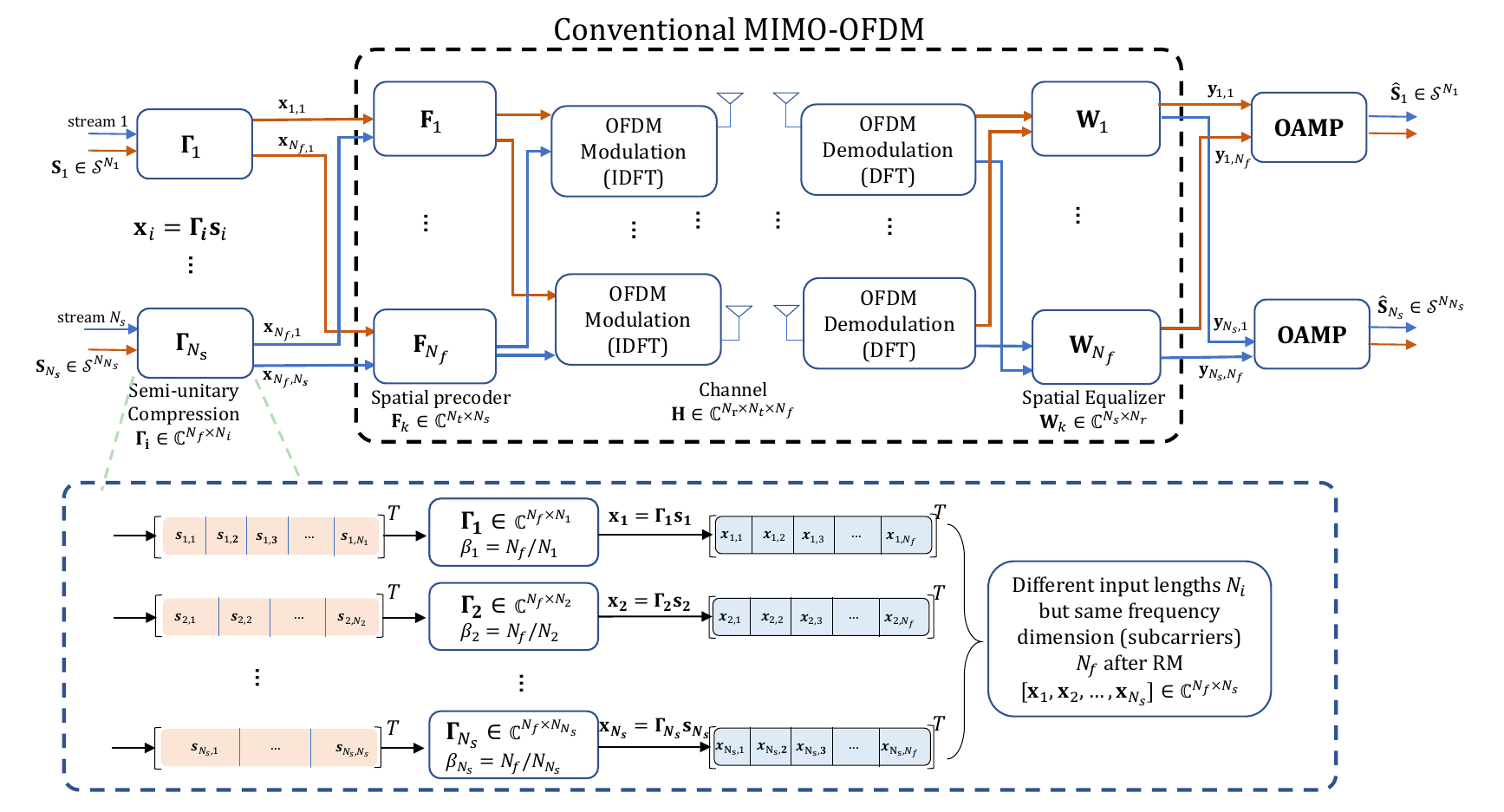}
    \caption{The proposed layered RM-MIMO-OFDM transmission system model. }
    \label{fig:systemmodel}
\end{figure*}

\subsection{Conventional MIMO-OFDM System}
\label{sec:conv_MIMO_OFDM}
Consider a standard MIMO-OFDM system with $N_f$ subcarriers. Let $\mathbf{H}_k \in \mathbb{C}^{N_r \times N_t}$ denote the spatial channel matrix of the $k$-th subcarrier, with $N_t$ and $N_r$ representing the number of transmit and receive antennas, respectively. Here, the spatial and frequency dimensions are decoupled to facilitate per-subcarrier processing. We assume perfect CSI at both ends and a cyclic prefix (CP) long enough to prevent inter-symbol interference. We assume that the transmitted data layer is mapped onto $N_s \le \min\{N_r, N_t\}$ layers, and the corresponding frequency-domain symbol matrix is denoted by $\mathbf{X} \in \mathbb{C}^{N_f \times N_s}$. To exploit the spatial degrees of freedom, we employ
singular value decomposition (SVD)-based precoding. For the $k$-th subcarrier, let
$\mathbf U_k\in\mathbb C^{N_r\times N_s}$ and
$\mathbf V_k\in\mathbb C^{N_t\times N_s}$
collect the left and right singular vectors associated
with the $N_s$ largest singular values of $\mathbf H_k$,
respectively, such that
$\mathbf U_k^{\rm H}\mathbf H_k\mathbf V_k
=\mathbf\Sigma_k$,
where $\mathbf\Sigma_k
=\operatorname{diag}\{\sigma_{k,1},\ldots,\sigma_{k,N_s}\}$
with the singular values arranged in non-increasing order.

After OFDM modulation (normalized IFFT and CP insertion) and demodulation (CP removal and FFT), the received signal on the $k$-th subcarrier is given by 
\begin{equation}\label{eq:precoding}
\Bar{\mathbf{y}}_k = \mathbf{H}_k \mathbf{F}_k \Bar{\mathbf{x}}_k + \Bar{\mathbf{z}}_k, \quad k=1, 2, \dots, N_f,
\end{equation}
where $\Bar{\mathbf{x}}_k \in \mathbb{C}^{N_s \times 1}$ is the transmitted symbol vector across $N_s$ spatial layers corresponding to the $k$-th subcarrier (the $k$-th column of $\mathbf{X}^T$), $\mathbf{F}_k \in \mathbb{C}^{N_t \times N_s}$ denotes the SVD-based precoding matrix. With SVD precoding, power can be allocated across the
parallel spatial modes. In this work, we adopt equal power allocation across all spatial layers and subcarriers for national simplicity and to isolate the gains from compression and per-layer rate adaptation. Then, $\mathbf{F}_k = \sqrt{P/N_s}\,\mathbf{V}_k$, where $P$ is the total transmit power per subcarrier. Nevertheless, our subsequent analytical framework extends directly to general power allocation profiles by absorbing the power weights into the equivalent channel singular values.
Here,  $\Bar{\mathbf{z}}_k \sim \mathcal{CN}(\mathbf{0}, N_0\mathbf{I}_{N_r})$ is the additive white Gaussian noise (AWGN). 

By applying the matching filter $\mathbf{W}_k = \mathbf{U}_k^H$ at the receiver, one transforms the MIMO channel into $N_s$ parallel spatial layers. The post-equalization signal for the $i$-th layer on the $k$-th subcarrier can be written as:
\begin{equation}\label{eq:mimoy}{y}_{k,i} = \lambda_{k,i} x_{k,i} + {z}_{k,i}, \quad i=1, \dots, N_s, \quad k= 1,\dots,N_f,
\end{equation}
where $\lambda_{k,i}= \sqrt{P/N_s}\sigma_{k,i}$ is the effective channel coefficient of the \(i\)-th spatial layer, including its allocated transmit power $P$, and $x_{k,i}$ is the symbol transmitted on the $k$-th subcarrier and the $i$-th layer. Consequently, for the energy-normalized symbol $x_{k,i}$, the effective SNR for each resource element is given by $\lambda^2_{k,i}/N_0$. Notably, this effective SNR fluctuates across different subcarriers and spatial layers due to the frequency-selective fading and the inherent power variations of the spatial eigen-modes.

\subsection{Proposed Layered RM MIMO-OFDM Model}

In this work, we extend the conventional MIMO-OFDM system by adding frequency-domain RM at the transmitter and OAMP detection at the receiver. Fig.~\ref{fig:systemmodel} shows how frequency-domain RM
\cite{liuRandomMultiplexing2026} changes the mapping on each layer
while retaining the same spatial precoder and combiner.

Specifically, the transmitter sends $N_s$ bit streams. After encoding and modulation, the \(i\)-th layer contains a modulation symbol vector \(\mathbf s_i\in\mathbb C^{N_i\times 1}\), where \(N_i\) denotes the number of modulation symbols. For the information-theoretic analysis, we assume
that the entries of $\mathbf s_i$ are independently
drawn from a complex constellation $\mathcal S$
(e.g., $M$-QAM) with zero mean and unit average power,
i.e., $\mathbb{E}[\mathbf s_i \mathbf s_i^H]=\mathbf{I}_{N_i}$.
We follow the concept of RM~\cite{liuRandomMultiplexing2026} and perform frequency-domain compression, where the block of $N_i$ symbols is mapped onto a block of $N_f$ frequency domain symbols with $N_f <= N_i$ (because of this dimensionality reduction, we refer to this mapping as ``compression’’). Specifically, we employ a \textit{Haar-distributed} semi-unitary matrix $\mathbf \Gamma_i \in \mathbb{C}^{N_f \times N_i}$ satisfying
$\mathbf \Gamma_i\mathbf \Gamma_i^H = \mathbf{I}_{N_f}$, that is independent of the CSI and define the per-layer compression factor as
\begin{equation}
    \beta_i \triangleq \frac{N_f}{N_i}.
\end{equation}
If $\beta_i=1$, the RM matrix
is square and unitary and generally mixes symbols across subcarriers. If $\beta_i<1$, we have $\mathbf \Gamma_i^H\mathbf \Gamma_i \neq \mathbf{I}_{N_i}$ due to
the dimensionality reduction. The resultant frequency-domain vector on layer $i$ 
\begin{equation}\label{eq:2a}
  \mathbf{x}_i = \mathbf \Gamma_i\mathbf{s}_i, \quad i=1,2,\cdots,N_s,
\end{equation}
satisfies $\mathbb E(\mathbf x_i\mathbf x_i^H) = \mathbf I_{N_f}$. Consequently, varying $\beta_i$ changes the number of input modulation symbols without changing the average transmit power per occupied subcarrier.

From \eqref{eq:mimoy}, the received signal on the $i$-th layer is  
\begin{equation}\label{eq:equal1}
    {\mathbf{y}}_i  = \mathbf{\Lambda}_i \mathbf{x}_i + {\mathbf{z}}_i,
\end{equation}
where ${\mathbf{z}}_i \sim \mathcal{CN}(\mathbf{0},N_0\mathbf{I}_{N_f})$, and

\begin{equation}\label{eq:estx}
    \mathbf{\Lambda}_i = \mathrm{diag}\left(\left[\lambda_{1,i},\lambda_{2,i},\cdots,\lambda_{N_f,i}\right]^T\right).  
\end{equation}
Combining \eqref{eq:2a} and \eqref{eq:equal1}, we have
\begin{equation}\label{eq:finalmodel}
  \mathbf{y}_i\triangleq \mathbf{\Lambda}_i\mathbf \Gamma_i\,\mathbf{s}_i + \mathbf{z}_i = \mathbf{A}_i\,\mathbf{s}_i + \mathbf{z}_i, \quad i =1,2\cdots,N_s,
\end{equation}
where $\mathbf{A}_i \triangleq \mathbf{\Lambda}_i\mathbf \Gamma_i$ is the effective channel matrix of the $i$-th layer combining the frequency-domain channel and RM, and $\mathbf{z}_i \sim \mathcal{CN}(\mathbf{0}, N_0\mathbf{I}_{N_f})$ represents the AWGN sample vector. 

In practical communication systems, the symbols  $s_i$ are generated by mapping the binary-coded outputs of the binary encoder ${\rm ENC}_i$ for stream $i$ to $M$-QAM modulation symbols via a standard one-to-one labeling (e.g., Gray labeling)
Let $R_i$ denote the binary coding rate of ${\rm ENC}_i$. Therefore, each symbol $s_i$ carries $R_i\times \log_2 M$  bits of information. The $N_i$ symbols are transmitted over $N_f$ subcarriers in a time interval (neglecting the OFDM CP) of duration $T = 1/\Delta f$ with $\Delta f$ being the subcarrier spacing. Therefore, the SE of layer $i$ in bit/s/Hz is given by 
\begin{equation} \label{eq:se}
    {\rm SE}_i = \frac{N_i R_i \log_2 M }{T \times N_f \Delta f} = \frac{N_i R_i \log_2 M}{N_f} =  \frac{R_i \log_2 M}{\beta_i}.
\end{equation}
We define the MI per symbol of layer $i$, denoted by $\mathcal I_i$ via \eqref{eq:finalmodel}
\begin{equation}
    \mathcal{I}_i = \frac{1}{N_i}I(\mathbf s_i;\mathbf y_i|\mathbf A_i).
\end{equation}
It follows that the maximum achievable SE for layer $i$ is given by $\max {\rm SE}_i = \mathcal I_i /\beta_i$. This is because, under independent layer decoding, reliable communication for layer $i$ requires $R_i \log_2 M <  \mathcal I_i$ (trivially from Shannon theorem). Hereafter, varying $\beta_i$ corresponds to adjusting the number of columns $N_i$ of $\mathbf{\Gamma}_i$ for a fixed $N_f$. Because each spatial layer exhibits a distinct eigenvalue profile while retaining conventional OFDM and SVD processing, both $\beta_i$ and the MCS can be adapted independently per layer to balance transmission rate against the spectral conditioning of $\mathbf{A}_i$. 

Moreover, equation \eqref{eq:se} reveals a fundamental coupling induced by compression: although decreasing $\beta_i$ scales the symbol-loading factor $1/\beta_i$ upward, it simultaneously alters the effective channel matrix $\mathbf{A}_i = \mathbf{\Lambda}_i \mathbf{\Gamma}_i$, thereby affecting both the per-symbol MI $\mathcal{I}_i$ and the convergence of practical detection. The following section characterizes the constrained MI of the resulting linear system and establishes its connection to iterative detection.

\section{Mutual Information and State Evolution Analysis}
\label{SEC2b}

In this section, we characterize the achievable rate and OAMP detection dynamics of a decoupled spatial layer within a unified RS analysis and state-evolution framework.

\subsection{Layered RM Linear Model}
\label{subsec:random_linear_model}

Since spatial layers are decoupled in \eqref{eq:finalmodel}, we drop the layer index $i$ and write
\begin{equation}\label{eq:system_model}
    \mathbf y=\mathbf A\mathbf s+\mathbf z,
\end{equation}
where $\mathbf A=\mathbf\Lambda\mathbf\Gamma\in\mathbb C^{N_f\times N}$ is the effective channel matrix, with $\mathbf\Lambda\in\mathbb C^{N_f\times N_f}$ denoting the diagonal channel coefficient matrix and $\mathbf\Gamma\in\mathbb C^{N_f\times N}$ being a channel-independent Haar-distributed semi-unitary matrix. The noise vector is distributed as $\mathbf z\sim\mathcal{CN}(\mathbf0,N_0\mathbf I_{N_f})$. We consider $\beta=\frac{N_f}{N}\in(0,1]$.

Define the Gram matrix of interest as
\begin{equation}
    \mathbf R\triangleq\mathbf A^H\mathbf A.
    \label{eq:sectionII_R}
\end{equation}
Since $\mathbf\Gamma\mathbf\Gamma^H=\mathbf I_{N_f}$, we have
$\mathbf A\mathbf A^H=\mathbf\Lambda\mathbf\Lambda^H$. The
eigenvalues of $\mathbf R$ are the 
channel gains $\{\lambda_k^2\}_{k=1}^{N_f}$, and $N-N_f$ additional zeros. For a given $\mathbf\Lambda$, changing $\beta$ alters the proportion of zero eigenvalues in  $\mathbf R$ without changing its nonzero eigenvalues.
In layered RM, $\beta$ can be adjusted by changing the number of columns of $\mathbf\Gamma$. We next characterize how $\beta$ affects the constrained MI.

\subsection{Replica Constrained MI of the Layered RM System}
Let $\mathrm{snr} \triangleq 1/N_0$ denote the input SNR. In the large-system limit where $N, N_f \to \infty$ with $N_f / N \to \beta$, the normalized constrained MI per input symbol is defined as
\begin{equation}\label{eq:sectionII_constrainedI}
    \mathcal{I}(\beta) \triangleq  \lim_{N \to \infty} \frac{1}{N}I(\mathbf{s}, \mathbf{y|A}) =  \lim_{N \to \infty} \frac{1}{N} \mathbb{E}_{\mathbf{A}, \mathbf{s}, \mathbf{y}} \left[ \log \frac{p(\mathbf{y} \mid \mathbf{s}, \mathbf{A})}{p(\mathbf{y} \mid \mathbf{A})} \right].
\end{equation}
Normalizing instead by the number of subcarriers yields the constrained MI per observation dimension,
\begin{equation}
    \mathcal{R}(\beta) \triangleq \lim_{N, N_f \to \infty} \frac{1}{N_f} \mathbb{E}_{\mathbf{A}, \mathbf{s}, \mathbf{y}} \left[ \log \frac{p(\mathbf{y} \mid \mathbf{s}, \mathbf{A})}{p(\mathbf{y} \mid \mathbf{A})} \right] = \frac{\mathcal{I}(\beta)}{\beta},
\end{equation}
which serves as our information-theoretic SE benchmark.

The empirical cumulative distribution function (CDF) of 
the eigenvalues of the Gram matrix $\mathbf R$ is defined as
\begin{equation}\label{eq:ecdf}
    F_{\mathbf R}^{N}(x)
    \triangleq
    \frac{1}{N}\sum_{k=1}^{N}
    \mathbb{I}\{\lambda^2_k\leq x\},
\end{equation}
where $\mathbb{I}\{\cdot\}$ is the indicator function. Note that $\lambda_k^2=0$ for $N_f <k\leq N$.
For the large-system analysis, we make the following 
assumption.

\begin{assumption}
\label{ass:spectral_convergence}
As $N, N_f \to \infty$ with $N_f / N \to \beta \in (0, 1]$, $F_{\mathbf{R}}^N$ converges almost surely to a deterministic limiting distribution $F_{\mathbf{R}, \beta}$ with finite first moment:
\begin{equation}
    \lim_{N\to\infty}\frac{1}{N}\operatorname{tr}(\mathbf R)
    =
    \int_0^\infty x\,{\rm d}F_{\mathbf R,\beta}(x)
    <\infty.
\end{equation}
\end{assumption}

Under Assumption \ref{ass:spectral_convergence}, we employ the RS framework, a statistical-mechanical approach widely used to analyze large random linear systems \cite{barbier2019optimal,tanakaStatisticalmechanicsApproachLargesystem2002}. The resulting asymptotic characterization of the constrained MI is given below.


\begin{theorem}[RS Constrained MI]
\label{thm:replica_capacity}
Under the RS ansatz, the asymptotic constrained MI in \eqref{eq:sectionII_constrainedI} is characterized by
\begin{equation}
    \mathcal I(\beta)
    \overset{\rm RS}{=}
    \inf_{(\rho,\nu)\in\mathcal F_\beta}
    \mathcal G(\rho,\nu;\beta),
    \label{eq:replica_MI}
\end{equation}
where the \emph{RS potential} is defined as
\begin{equation}
    \mathcal G(\rho,\nu;\beta)
    \triangleq
    \mathcal I_1(\rho)
    +\mathcal I_2(\nu;\beta)
    -\log(\rho+\nu),
    \label{eq:rs_potential}
\end{equation}
with $\mathcal I_1(\rho)$ and $\mathcal I_2(\nu;\beta)$ given by
\begin{subequations}
\begin{align}
    \mathcal I_1(\rho)
    &\triangleq
    \lim_{N\to\infty}\frac{1}{N}
    I\left(\mathbf s;
    \sqrt{\rho}\mathbf s+\mathbf w\right),
    \label{eq:I1_def}\\
    \mathcal I_2(\nu;\beta)
    &\triangleq
    \lim_{N_f\to\infty}\frac{\beta}{N_f}
    \log\det\left(
    \nu\mathbf I_N+{\rm snr}\mathbf R
    \right),
    \label{eq:I2_def}
\end{align}
\end{subequations}
with $\mathbf w\sim\mathcal{CN}(\mathbf 0,\mathbf I_N)$.
For a fixed $\beta$, the derivatives with respect to $\rho$
and $\nu$ are
\begin{subequations}\label{eq:derivative}
\begin{align}
    \mathcal I_1'(\rho)
    &=
    \lim_{N\to\infty}\frac{1}{N}
    \mathbb E\left[
    \left\|
    \mathbf s-
    \mathbb E\left[
    \mathbf s\mid\sqrt{\rho}\mathbf s+\mathbf w
    \right]
    \right\|^2
    \right],
    \label{eq:scalar_mmse_def}\\
    \mathcal I_2'(\nu;\beta)
    &=
    \lim_{N_f\to\infty}\frac{\beta}{N_f}
    \operatorname{tr}\left[
    \left(
    \nu\mathbf I_N+{\rm snr}\mathbf R
    \right)^{-1}
    \right].
    \label{eq:lm_mse_from_I2}
\end{align}
\end{subequations}
The set of stationary points is defined as
\begin{equation}
    \mathcal F_\beta
    \triangleq
    \left\{
    (\rho,\nu):\rho\geq0,\nu>0,
    \mathcal I_1'(\rho)
    =
    \mathcal I_2'(\nu;\beta)
    =
    \frac{1}{\rho+\nu}
    \right\}.
    \label{eq:rs_fixed_point_set}
\end{equation}
\end{theorem}
\begin{proof}
See Appendix~\ref{app:proof_thm_replica_capacity}.
\end{proof}
We refer to each pair $(\rho,\nu)\in\mathcal{F}_\beta$ as a \emph{fixed point}, as it satisfies the fixed point equation $\mathcal{I}_1'(\rho)=\mathcal{I}_2'(\nu;\beta)=1/(\rho+\nu)$ in \eqref{eq:rs_fixed_point_set}, which can be equivalently written as the coupled fixed-point equations $\nu=1/\mathcal{I}_1'(\rho)-\rho$ and $\rho=1/\mathcal{I}_2'(\nu;\beta)-\nu$. Each fixed point in $\mathcal{F}_\beta$ is a stationary point of the RS potential $G(\rho,\nu;\beta)$ in \eqref{eq:rs_potential}, and we denote a fixed point attaining the infimum in \eqref{eq:replica_MI} by $(\rho^\star,\nu^\star)$. Note that the derivations in \eqref{eq:derivative} hold for any fixed point $(\rho,\nu)\in\mathcal{F}_\beta$, not solely for $(\rho^\star,\nu^\star)$.

To separate the contributions of the input prior and the linear channel, we write $\mathcal I_2(\nu;\beta)=\log\nu+\mathcal I_{\rm ch}(\nu;\beta)$, where
\begin{equation}
    \mathcal I_{\rm ch}(\nu;\beta)
    \triangleq
    \lim_{N_f\to\infty}\frac{\beta}{N_f}
    \log\det\left(
        \mathbf I_N+\frac{{\rm snr}}{\nu}\mathbf R
    \right).
\end{equation}
This term represents the asymptotic Gaussian-input MI per transmitted symbol of the effective linear channel $\mathbf A$ with input covariance $\nu^{-1}\mathbf I_N$. Accordingly, the RS constrained MI can be equivalently expressed as
\begin{equation}
    \mathcal I(\beta)
    \overset{\rm RS}{=}
    \mathcal I_1(\rho^\star)
    +
    \mathcal I_{\rm ch}(\nu^\star;\beta)
    -
    \log\left(1+\frac{\rho^\star}{\nu^\star}\right).
    \label{eq:replica_MI_decomposition}
\end{equation}
This decomposition separates the RS constrained MI into three terms: $\mathcal I_1(\rho^\star)$ is the MI of a scalar AWGN channel with effective SNR $\rho^\star$ and input $\mathbf s$ (e.g., M-QAM constellation with uniform probability), while $\mathcal I_{\rm ch}(\nu^\star;\beta)$ is the Gaussian-input MI of the effective linear channel with effective precision $\nu^\star$. The final logarithmic term accounts for the coupling in the RS formulation. All three terms are evaluated at the fixed point $(\rho^\star,\nu^\star)$.




\subsection{Fixed-Point Characterization of RS MI}

The RS MI is determined by the fixed point with the lowest RS potential. To study which fixed point can be reached by iterative detection, each fixed point equation in \eqref{eq:replica_MI} can be solved using the following recursion for $t=0,1,2,\cdots$:
\begin{subequations}\label{eq:oamp_state_evolution}
\begin{align}
\rho^{(t)}
&=
\frac{1}{\mathcal I_2'(\nu^{(t)};\beta)}
-\nu^{(t)},
\label{eq:se_linear_ext}\\
\nu^{(t+1)}
&=
\frac{1}{\mathcal I_1'(\rho^{(t)})}
-\rho^{(t)},
\label{eq:se_nonlinear_ext}
\end{align}
\end{subequations}
initialized with $\nu^{(0)}=1$. If the iteration converges, its limit belongs to $\mathcal F_\beta$. This recursion coincides the state evolution of the OAMP, as discussed in Section III-D. When multiple fixed points exist, the one reached by OAMP may not attain the global RS infimum in \eqref{eq:replica_MI}.

To avoid any misinterpretation, recall from Theorem~\ref{thm:replica_capacity} that $\mathcal{I}(\beta)=\mathcal G(\rho^\star,\nu^\star;\beta)$. If the recursion in \eqref{eq:oamp_state_evolution} converges to a fixed point $(\rho_1,\nu_1)\in\mathcal{F}_\beta$ distinct from the global minimum, then $\mathcal G(\rho_1,\nu_1;\beta)>\mathcal{I}(\beta)$. Crucially, the RS potential evaluated at a suboptimal fixed point does not represent an achievable MI. Rather, the positive gap $\mathcal G(\rho_1,\nu_1;\beta)-\mathcal{I}(\beta)$ merely reflects the suboptimality of $(\rho_1,\nu_1)$, whereas the remaining terms $\mathcal{I}_2(\nu_1;\beta)-\log(\rho_1+\nu_1)$ carry no operational rate meaning at this point. Because OAMP decouples the linear system into an equivalent scalar AWGN channel $\sqrt{\rho_1}\mathbf{s}+\mathbf{w}$, the rate achievable by OAMP detection followed by decoding is governed solely by $\mathcal{I}_1(\rho_1)$, which satisfies $\mathcal{I}_1(\rho_1)<\mathcal{I}(\beta)<\mathcal G(\rho_1,\nu_1;\beta)$.

To understand how compression limits detection performance, we first study the maximum effective SNR that the decoupling operation in \eqref{eq:oamp_state_evolution} can provide for a given channel and compression factor. By the I-MMSE relationship \cite{guo2005mutual}, $\mathcal I_1'(\rho)$ in \eqref{eq:scalar_mmse_def} represents the normalized MSE of estimating $\mathbf s$ from the equivalent AWGN observation $\sqrt{\rho}\mathbf s+\mathbf w$. For uncoded finite-alphabet signaling with a nondegenerate constellation, this MMSE remains strictly positive at any finite $\rho$ and approaches zero as $\rho\to\infty$ \cite{guo2011estimation}. The derivative $\mathcal I_2'(\nu;\beta)$ depends on the eigenvalue distribution of $\mathbf R$ and can be expressed using its Stieltjes transform as
\begin{subequations}\label{eq:tau_L}
\begin{align}
    \mathcal I_2'(\nu;\beta)
    &=
    \lim_{N_f\to\infty}\frac{\beta}{N_f}
    \operatorname{tr}
    \left[
        \left(\nu\mathbf I_N+{\rm snr}\mathbf R\right)^{-1}
    \right]
    \label{eq:tau}\\
    &=
    \frac{1}{{\rm snr}}
    f_{\rm S}\left(-\frac{\nu}{{\rm snr}}\right),
    \label{eq:f_s}
\end{align}
\end{subequations}
where
\begin{equation}
    f_{\rm S}(x)
    \triangleq
    \lim_{N\to\infty}\frac{1}{N}
    \operatorname{tr}
    \left[
        \left(\mathbf R-x\mathbf I_N\right)^{-1}
    \right]
\end{equation}
denotes the Stieltjes transform of the limiting eigenvalue distribution of $\mathbf R$ \cite{lozano2006optimum,tulinoRandomMatrixTheory2004}. Defining $\tau_{\rm L}\triangleq\mathcal I_2'(\nu;\beta)$, we obtain
\begin{equation}
    \nu=-{\rm snr}\,f_{\rm S}^{-1}({\rm snr}\cdot\tau_{\rm L}),
    \label{eq:nu}
\end{equation}
where $f_{\rm S}^{-1}$ denotes the inverse of $f_{\rm S}$.

Substituting \eqref{eq:nu} into \eqref{eq:se_linear_ext}, we express $\rho$ in terms of $\tau_{\rm L}$ as
\begin{subequations}\label{eq:rho}
\begin{align}
    \rho
    &=
    \frac{1}{\tau_{\rm L}}
    +{\rm snr}\,f_{\rm S}^{-1}({\rm snr}\cdot\tau_{\rm L})\\
    &=
    {\rm snr}\,f_{\rm R}(-{\rm snr}\cdot\tau_{\rm L}),
    \label{eq:eta_LM}
\end{align}
\end{subequations}
where $f_{\rm R}(x)=f_{\rm S}^{-1}(-x)-1/x$ denotes the R-transform of the limiting eigenvalue distribution of $\mathbf R$ \cite{tulinoRandomMatrixTheory2004}. The R-transform depends on $\beta$ through the eigenvalue distribution of $\mathbf R$. Changing $\beta$ therefore alters the relationship between $\rho$ and $\tau_{\rm L}$. The following lemma gives an upper bound on the effective SNR $\rho$.

\begin{lemma}[Upper Bound on  effective SNR $\rho$]
\label{lemma:maxrho}
Under Assumption~\ref{ass:spectral_convergence}, for a given input SNR and compression factor $\beta\in(0,1]$, the effective SNR $\rho$ satisfies
\begin{equation}
    \rho\leq\gamma(\beta)
    \triangleq
    {\rm snr}\lim_{N\to\infty}
    \frac{1}{N}\operatorname{tr}(\mathbf R)
    <\infty.
    \label{eq:rhomax}
\end{equation}
This particular value is often referred to as the matched-filter bound for the underlying channel.
Moreover, this upper bound is asymptotically attained as $\tau_{\rm L}\to0$.
\end{lemma}

\begin{proof}
From \eqref{eq:se_linear_ext}, we have
\begin{equation}
    \rho=\frac{1}{\tau_{\rm L}}-\nu,
    \label{eq:rho_tau_nu}
\end{equation}
where
\begin{equation}
    \tau_{\rm L}
    =
    \lim_{N\to\infty}\frac{1}{N}
    \operatorname{tr}
    \left[
        (\nu\mathbf I_N+{\rm snr}\mathbf R)^{-1}
    \right].
\end{equation}
Since $1/(\nu+{\rm snr}x)$ is convex for $x\geq0$, Jensen's inequality gives
\begin{equation}
    \tau_{\rm L}
    \geq
    \left(
        \nu+{\rm snr}\lim_{N\to\infty}
        \frac{1}{N}\operatorname{tr}(\mathbf R)
    \right)^{-1}.
\end{equation}
Combining this inequality with \eqref{eq:rho_tau_nu} yields $\rho\leq\gamma(\beta)$.

To establish the asymptotic tightness of this bound, we use the R-transform representation in \eqref{eq:eta_LM}. As $\tau_{\rm L}\to0$, we obtain
\begin{equation}
\begin{aligned}
    \lim_{\tau_{\rm L}\to0}\rho
    &=
    {\rm snr}\lim_{x\to0^-}f_{\rm R}(x)=
    {\rm snr}\lim_{N\to\infty}
    \frac{1}{N}\operatorname{tr}(\mathbf R)=\gamma(\beta),
\end{aligned}
\end{equation}
where we have used the first-moment property of the R-transform. Thus, $\gamma(\beta)$ is the supremum of the effective SNR.
\end{proof}

\begin{figure}
    \centering    \includegraphics[width=1.0\linewidth]{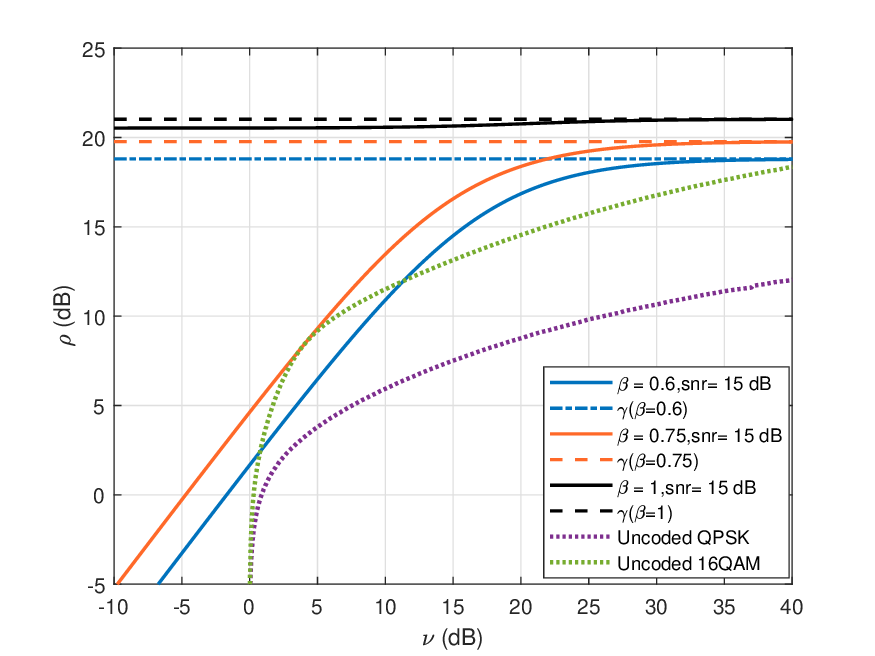}
    \caption{Two fixed-point functions in \eqref{eq:oamp_state_evolution} for different compression factors $\beta$ and uncoded modulations at an input SNR of $15$ dB.}
    \label{fig:rho_nu_fb}
\end{figure}

Fig.~\ref{fig:rho_nu_fb} illustrates the fixed-point relations in \eqref{eq:oamp_state_evolution} and the upper bounds $\gamma(\beta)$ from Lemma~\ref{lemma:maxrho} at an input SNR of $15\text{ dB}$ for $\beta\in\{0.6,0.75,1\}$, where the curve intersections give the admissible fixed points in $\mathcal{F}_\beta$. Decreasing $\beta$ shifts the channel-dependent curves and $\gamma(\beta)$ downward, making higher-order modulations more susceptible to low-SNR intersections. Specifically, while uncoded QPSK retains only a high-SNR fixed point across all three values of $\beta$, uncoded 16QAM transitions from a single high-SNR fixed point at $\beta=1$ to multiple coexisting fixed points at $\beta=0.6$, causing the recursion in \eqref{eq:oamp_state_evolution} to be trapped at a low-SNR fixed point. Therefore, varying $\beta$ alters the fixed-point structure and directly impacts both the MI and detection reliability, which will be investigated in detail in Section~\ref{sec:replica_characterization}.




\subsection{Connection to OAMP/VAMP}
\label{subsec:two_module_inference}

In the large-system limit with $N_f \to \infty$, \eqref{eq:oamp_state_evolution} describes the state evolution of OAMP/VAMP state evolution \cite{maOrthogonalAMP2017b,ranganVectorApproximateMessage2019a} and its fixed points satisfy \eqref{eq:rs_fixed_point_set}. It has been established that the state evolution converges for the RM linear system \cite{liuRandomMultiplexing2026}. If the state evolution has a unique fixed point, OAMP achieves the MMSE predicted by the replica analysis. 

Specifically, OAMP consists of two iterative modules:
a linear module (LM) and a nonlinear module (NLM).
Given the input precision $\nu$, the LM uses $\mathbf y$
and $\mathbf A$ to produce an equivalent AWGN observation
with effective SNR $\rho$, from which the NLM estimates
the transmitted symbols by exploiting the input prior.
Let $\tau_{\rm N}$
denote the normalized MSE functions of the NLM,
respectively.
These functions
correspond to the derivatives of the RS potential terms:
\begin{equation}\label{eq:LM_NLM}
    \tau_{\rm L}=\mathcal I_2'(\nu;\beta),
    \qquad
    \tau_{\rm N}=\mathcal I_1'(\rho).
\end{equation}

When multiple fixed points exist, the solution reached by OAMP depends on the initialization of its state evolution. For a Bayes-matched NLM, the MMSE function satisfies
$\tau_{\rm N}'(\rho)\leq-\tau_{\rm N}^2(\rho)$
\cite{guo2011estimation,payaro2009hessian}.
Consequently, the extrinsic precision
$1/\tau_{\rm N}(\rho)-\rho$ is nondecreasing in $\rho$.
Together with the monotonicity of the LM function \cite{liu2023OAMP}, this ensures that state evolution initialized with $\nu^{(0)} = 1$ converges to the fixed point with the smallest effective SNR, which we refer to as the first fixed point. The RS potential at the first fixed point may exceed the RS MI; however, this RS potential does not represent an achievable MI. Since this fixed point determines the effective SNR reached by OAMP, we focus on it in the following analysis.

For a given channel, the LM function depends on $\beta$, while the NLM function depends on the input distribution and receiver configuration. We consider three ways to adapt these functions.

\subsubsection{NLM Design With a Fixed LM}

For a fixed LM function, the input distribution or channel code is designed to adapt the NLM function and approach the constrained MI of the given linear system \cite{liu2021capacity,liu2023OAMP}. 
\subsubsection{LM Adaptation With a Fixed NLM}

For practical coded transmission, let $\mu\in\mathcal M$
denote the selected MCS, where $\mathcal M$ is the set
of supported MCSs. We denote corresponding NLM function
$m_\mu(\rho) = \mathcal I_1'(\rho)$ for notational simplicity, which depends on the modulation and coding structure. We retain the same
state-evolution recursion with $\tau_{\rm N}(\rho)=m_\mu(\rho)$.
With the NLM function fixed, we adapt the compression
ratio $\beta$ to modify the LM function and control which fixed point OAMP reaches.

\subsubsection{Joint compression factor and MCS Adaptation}

We jointly select the compression factor $\beta$ and MCS \(\mu\in\mathcal M\) to maximize SE subject to a predicted BLER constraint. The reliability constraint is evaluated at the fixed point reached by OAMP from the given initialization.

In the following sections, we study how the fixed points depend on $\beta$ and the channel eigenvalue distribution.

\section{Instantaneous-Channel Analysis and Adaptive Compression Design}
\label{sec:replica_characterization}

In this section, given the channel eigenvalues of a spatial layer, we study how $\beta$ affects the RS potential and OAMP detection performance. Our objective is to determine the compression factor and MCS that maximize the SE under a BLER constraint. 

\subsection{Effect of Compression on the LM Function}
Let $\{\lambda_k^2\}_{k=1}^{N_f}$ denote its instantaneous channel eigenvalue profile for a given spatial layer. Combining \eqref{eq:LM_NLM} and \eqref{eq:nu}, we re-express the LM MSE as
\begin{equation}
    \tau_{\rm L}(\nu;\beta)
    =
    \frac{1-\beta}{\nu}
    +
    \frac{\beta}{N_f}
    \sum_{k=1}^{N_f}
    \frac{1}{\nu+\mathrm{snr}\lambda_k^2}.
    \label{eq:instantaneous_LM}
\end{equation}
Changing $\beta$ adjusts the LM function by altering the proportion of zero eigenvalues in $\mathbf R$. 

Define
\begin{equation}
    \mathcal Q(\nu)
    \triangleq
    \frac{1}{N_f}
    \sum_{k=1}^{N_f}
    \frac{{\rm snr}\lambda_k^2}
    {\nu+{\rm snr}\lambda_k^2},
    \label{eq:instantaneous_Q}
\end{equation}
then  \eqref{eq:instantaneous_LM} is rewritten as
\begin{equation}
    \tau_{\rm L}(\nu;\beta)
    =
    \frac{1-\beta\mathcal Q(\nu)}{\nu},
\end{equation}
and the corresponding effective SNR is given by
\begin{equation}
    \rho(\nu;\beta)
    =
    \frac{\beta\nu\mathcal Q(\nu)}
    {1-\beta\mathcal Q(\nu)}.
    \label{eq:instantaneous_rho}
\end{equation}
For any fixed $\nu>0$, we have
\begin{equation}\label{eq:rho_beta}
    \frac{\partial\rho(\nu;\beta)}{\partial\beta}
    =
    \frac{\nu\mathcal Q(\nu)}
    {[1-\beta\mathcal Q(\nu)]^2}
    >0.
\end{equation} 
Equation \eqref{eq:rho_beta} indicates that, for fixed $\nu$ and $N_f$, increasing $N$ (i.e., increasing the number of input symbols) decreases $\beta$, thereby reducing $\rho$.

We now examine whether the increased number of transmitted symbols can nevertheless improve the spectral efficiency per subcarrier.

\begin{lemma}[Monotonicity Along RS Fixed-Point Branches]
\label{lem:monotonic_constrainedi}
For a fixed input SNR and nonzero eigenvalue profile of
$\mathbf R$, the normalized RS potential along any
differentiable fixed-point branch $(\rho,\nu)\in\mathcal F_\beta$
satisfies
\begin{equation}
\begin{aligned}
&\frac{{\rm d}}{{\rm d}\beta}
\frac{\mathcal G(\rho,\nu;\beta)}{\beta} =
-\frac{1}{\beta^2}
\left[
\mathcal I_1(\rho)
-\log\left(1+\frac{\rho}{\nu}\right)
\right]\leq 0.
\end{aligned}
\label{eq:FP_MI_monotonicity}
\end{equation}
For Gaussian signaling, the normalized RS potential is
independent of $\beta$ and equals
\begin{equation}
\mathcal R(\beta)
= \frac{\mathcal G(\rho,1;\beta)}{\beta}=
\frac{1}{N_f}
\sum_{k=1}^{N_f}
\log(1+{\rm snr}\lambda_k^2).
\end{equation}
\end{lemma}
\begin{proof}
See Appendix \ref{app:proof_R_beta}.
\end{proof}

The Gaussian-input capacity is independent of $\beta$ and provides an upper bound on the RS MI. Reducing $\beta$ can bring the RS MI closer to the Gaussian-input capacity, but it also reduces the LM output SNR. Therefore, it becomes more difficult to recover the transmitted symbols. Next, we examine whether OAMP can achieve the RS MI, and identify the corresponding conditions for attainability.

\subsection{RS Potential Gap and Phase Transition}
When multiple fixed points coexist, the RS potential evaluated at the first fixed point reached by OAMP can exceed the RS MI~\cite{barbier2018mutual,liu2024capacity}. We define the RS potential gap between this first fixed point and the global RS infimum as
\begin{equation}
    \Delta_{\rm OAMP}
    \triangleq
    \beta[\mathcal R_1(\beta)-\mathcal R(\beta)]
    \geq0,
    \label{eq:rs_potential_gap}
\end{equation}
where $\mathcal{R}_1(\beta)$ denotes the normalized RS potential at $(\rho_1,\nu_1)$ and $\mathcal{R}(\beta)$ is the normalized RS MI. Because increasing $\beta$ improves the MSE output SNR for a given $\nu$, it is natural to ask whether a larger $\beta$ also narrows $\Delta_{\mathrm{OAMP}}$.

\begin{proposition}[Monotonicity of the RS Potential Gap Along Fixed-Point Branches]
\label{prop:rs_gap_monotonicity}
On any interval of $\beta$ over which the first fixed point $(\rho_1,\nu_1)$ and the RS-optimal fixed point $(\rho^\star,\nu^\star)$ are differentiable with respect to $\beta$, it holds that
\begin{equation}
    \frac{\mathrm{d}\Delta_{\mathrm{OAMP}}}{\mathrm{d}\beta}
    \ge
    \frac{\Delta_{\mathrm{OAMP}}}{\beta}
    \ge 0.
    \label{eq:rs_gap_monotonicity}
\end{equation}
\end{proposition}

\begin{proof}
See Appendix~\ref{app:rs_gap_monotonicity}.
\end{proof}

Proposition~\ref{prop:rs_gap_monotonicity} implies that with multiple fixed points, $\Delta_{\mathrm{OAMP}}$ may not be reduced by increasing $\beta$ along a differentiable fixed-point branch. To reduce the gap, OAMP must therefore escape the low-SNR branch and transition to a higher-SNR fixed point.

To characterize the disappearance of the low-SNR fixed point, we express the compression factor as a function of the fixed-point SNR.  Substituting the NLM fixed-point relation into \eqref{eq:instantaneous_rho} yields
\begin{equation}
    \beta(\rho)
    =
    \frac{\rho m(\rho)}{\mathcal{Q}(\nu(\rho))},
    \label{eq:beta_fixed_point}
\end{equation}
where $m(\rho)$ is the NLM MSE function and $\nu(\rho)=1/m(\rho)-\rho$. For a given $\beta$, the admissible fixed points correspond to the intersections of $\beta(\rho)$ with the horizontal level $\beta$. As $\beta$ increases, the first fixed point tracks the low-SNR branch until $\beta(\rho)$ attains a local maximum, beyond which this fixed point ceases to exist. The next proposition characterizes the resulting phase transition and gap drop.

\begin{proposition}[Compression-Induced Phase Transition
and Gap Reduction]
\label{prop:compression_transition}
Suppose that, as $\rho$ increases from zero, $\beta(\rho)$
reaches its first local maximum at $\rho=\rho_c>0$,
where $\beta'(\rho_c)=0$ and $\beta''(\rho_c)<0$.
Then, with $\nu_c=\nu(\rho_c)$, we have
\begin{equation}
    \frac{1}{\rho_c}
    +
    \frac{m'(\rho_c)}{m(\rho_c)}
    =
    -\frac{\mathcal Q'(\nu_c)}{\mathcal Q(\nu_c)}
    \left(
    \frac{m'(\rho_c)}{m^2(\rho_c)}+1
    \right),
    \label{eq:phase_transition_condition}
\end{equation}
where
\begin{equation}
    \mathcal Q'(\nu)
    =
    -\frac{1}{N_f}
    \sum_{k=1}^{N_f}
    \frac{\mathrm{snr}\lambda_k^2}
    {(\nu+\mathrm{snr}\lambda_k^2)^2}.
\end{equation}
The critical compression factor is
\begin{equation}
    \beta_c
    =
    \frac{\rho_c m(\rho_c)}
    {\mathcal Q(\nu_c)},
    \label{eq:critical_beta}
\end{equation}
provided that $\nu_c>0$ and $0<\beta_c\leq1$.

For $0<\beta_c<1$, let
$\rho_+=\lim_{\beta\to\beta_c^+}\rho_1(\beta)$ denote
the effective SNR reached immediately after the
transition. Then $\rho_+>\rho_c$, and
\begin{equation}
\begin{aligned}
    &\Delta_{\rm OAMP}(\beta_c^-)
    -\Delta_{\rm OAMP}(\beta_c^+)\\
    &=
    \int_{\rho_c}^{\rho_+}
    \frac{\nu'(\rho)\mathcal Q(\nu(\rho))}
    {\nu(\rho)}
    [\beta_c-\beta(\rho)]\,{\rm d}\rho
    >0.
\end{aligned}
\label{eq:gap_transition_reduction}
\end{equation}
\end{proposition}

\begin{proof}
See Appendix~\ref{app:phase_transition}.
\end{proof}

Together, Propositions~\ref{prop:rs_gap_monotonicity}
and \ref{prop:compression_transition} characterize
the variation of the RS potential gap with $\beta$.
The \textit{gap is nondecreasing} along fixed-point branches
but decreases strictly across the phase-transition
boundary. Hence, crossing this boundary may improve
both the estimation performance of OAMP and the
agreement between its RS potential and the global
RS infimum.

\textit{Remark 1:}
For a fixed channel eigenvalue profile with
$\lambda_k^2>0$ for all $k$,
$\mathcal Q(\nu(\rho))\to1$ as
$\mathrm{snr}\to\infty$ for any fixed $\rho>0$
with finite $\nu(\rho)>0$.
Consequently, the fixed-point parameterization
reduces to
\begin{equation}
    \beta(\rho)\to\rho m(\rho).
\end{equation}
If the first nondegenerate local maximizer of the
limiting curve remains the first on the admissible
branch, the implicit function theorem gives
\begin{equation}
    \lim_{\mathrm{snr}\to\infty}\beta_c
    =
    \rho_c^\infty m(\rho_c^\infty),
    \label{eq:high_snr_beta_c}
\end{equation}
where $\rho_c^\infty$ is the first nondegenerate
local maximizer of $\rho m(\rho)$, satisfying
\begin{equation}
    m(\rho_c^\infty)
    +
    \rho_c^\infty m'(\rho_c^\infty)=0.
\end{equation}
Thus, the limiting critical compression factor depends
only on the NLM function. For coded transmission,
different MCSs yield different phase-transition
boundaries even under the same channel realization
and input SNR.

\begin{figure}[t]
    \centering
    \begin{subfigure}[t]{3in}
        \includegraphics[width=3in]{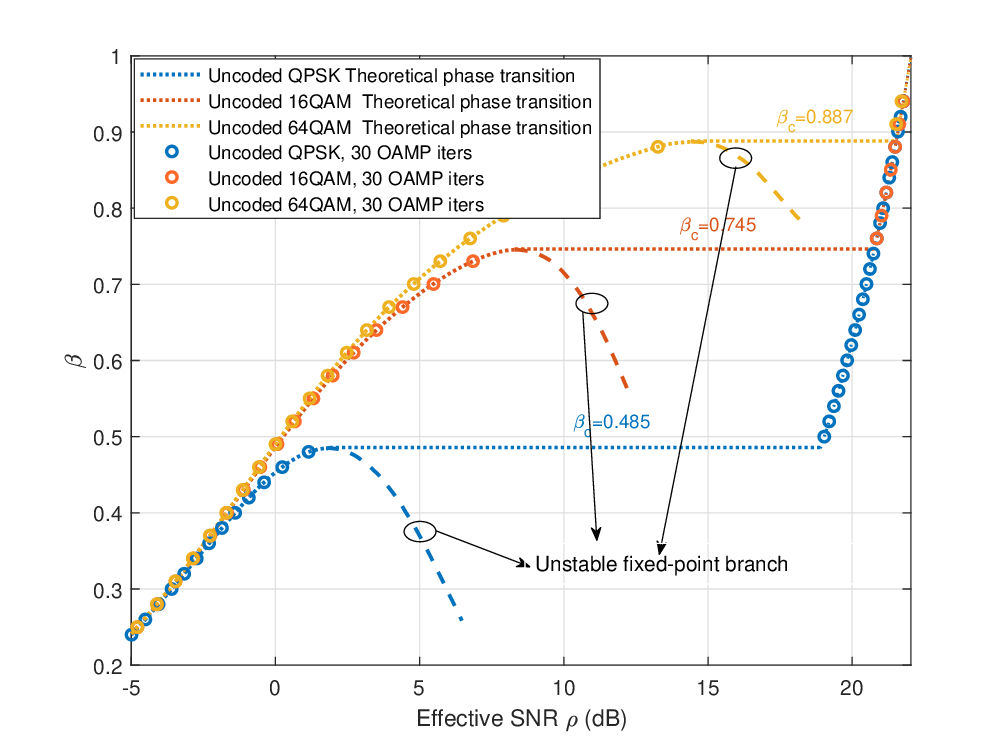}
        \caption{compression factor $\beta$ versus effective
        SNR $\rho$ for uncoded QPSK, 16QAM, and 64QAM.}
        \label{fig.uncoded}
    \end{subfigure}
    \begin{subfigure}[t]{3in}
        \includegraphics[width=3in]{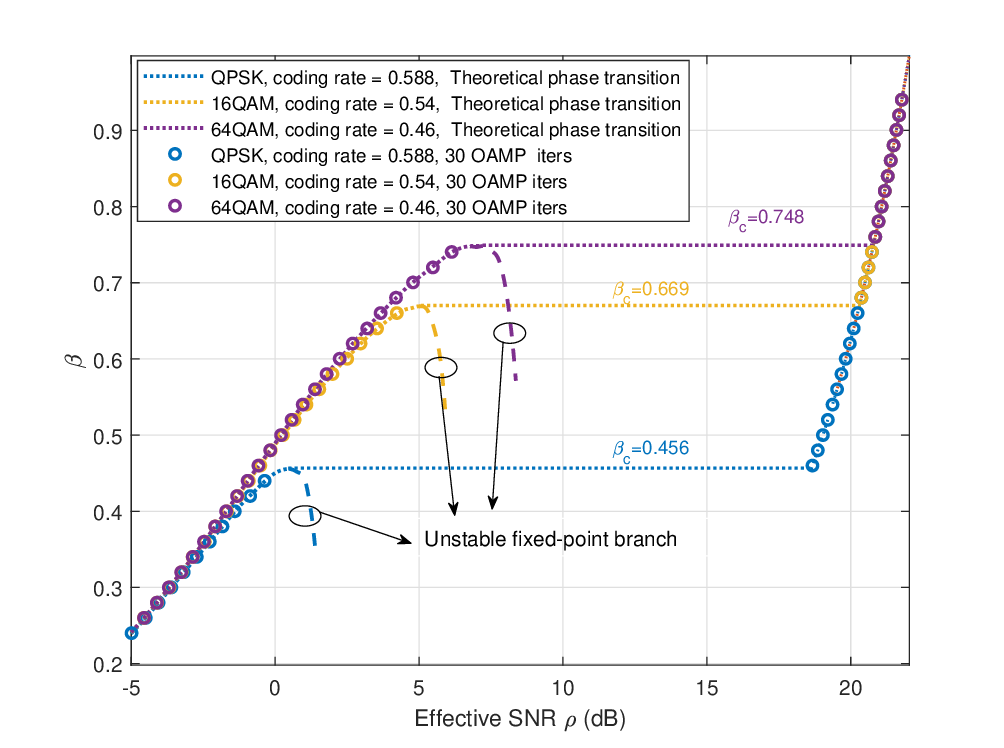}
        \caption{compression factor $\beta$ versus effective
        SNR $\rho$ for different MCSs.}
        \label{fig.coded}
    \end{subfigure}
    \caption{Fixed-point transitions for uncoded and coded
    signaling at an input SNR of $10$~dB.}
    \label{fig.transition}
\end{figure}

Fig.~\ref{fig.transition} illustrates the fixed-point transitions
at an input SNR of $10$~dB. For the theoretical case, we determine $\beta_c$ from the first
local maximum of $\beta(\rho)$ in
\eqref{eq:beta_fixed_point} for uncoded and coded transmission. In the case of practical OAMP iteration, for uncoded signaling in
Fig.~\ref{fig.transition}(a), we evaluate the OAMP state evolution using the symbol-wise MMSE of each constellation.
For coded signaling in Fig.~\ref{fig.transition}(b), we obtain the NLM transfer function $m_\mu(\rho)$ for each MCS through Monte Carlo simulations over a scalar AWGN channel using 5G NR LDPC codes~\cite{38212}. At each
effective SNR $\rho$, the soft demapper provides bit
log-likelihood ratios (LLRs) to the LDPC decoder, which performs up to $25$ belief propagation (BP) iterations. The demapper
then incorporates the extrinsic information from the decoder to compute the posterior symbol variances. We estimate
$m_\mu(\rho)$ by averaging these variances over $20,000$ modulation symbols. The resulting transfer
function is tabulated offline and interpolated at each
OAMP state evolution iteration, thereby accounting for
decoder feedback. In both cases, for uncoded QPSK, 16QAM,
and 64QAM, the critical compression ratios are $0.485$,
$0.745$, and $0.887$, respectively. With corresponding
code rates of $0.588$, $0.54$, and $0.46$, these thresholds
decrease to $0.456$, $0.669$, and $0.748$, respectively.
At $\beta\approx0.70$, coded 16QAM operates above its
transition threshold, whereas coded 64QAM remains below its threshold. Take the coded 16QAM as the example, increasing $\beta$ from $0.669$ to $0.670$ raises the effective SNR after $30$ OAMP iterations from $4.8\text{ dB}$ to $20.5\text{ dB}$ after $30$ OAMP state evolution iterations.

Although the phase transition reduces the RS potential
gap, the remaining gap depends on the effective SNR
reached after the transition. We therefore derive
upper bounds on the gap in terms of the effective
SNR at the first fixed point.

\begin{proposition}[Upper Bounds on the RS Potential Gap]
\label{prop:rs_gap_bound}
For $0<\beta\leq1$ and $\gamma(\beta)>0$, let $\rho_1$
denote the effective SNR at the first fixed point
and let $\tau_1=m(\rho_1)$. The RS potential gap
satisfies
\begin{equation}
    0\leq\Delta_{\rm OAMP}
    \leq\min\{B_1,B_2\},
    \label{eq:rs_gap_upper_bound}
\end{equation}
where
\begin{equation}
    B_1=(\gamma(\beta)-\rho_1)\tau_1,
    \label{eq:rs_gap_B1}
\end{equation}
and
\begin{equation}
\begin{aligned}
    B_2
    ={}&
    \beta\log\frac{\gamma(\beta)}{\rho_1}
    +(1-\beta)\log
    \frac{(1-\beta)\gamma(\beta)}
    {\gamma(\beta)-\beta\rho_1}.
\end{aligned}
\end{equation}
Here $\gamma(\beta)$ is defined in
Lemma~\ref{lemma:maxrho}. For $\beta=1$, $B_2$
reduces to $\log(\gamma(1)/\rho_1)$.
\end{proposition}

\begin{proof}
See Appendix~\ref{Appendix:B}.
\end{proof}

\textit{Remark 2:}
For fixed $0<\beta<1$, define
$\epsilon\triangleq1-\rho_1/\gamma(\beta)$.
Substituting this definition into $B_2$ gives
\begin{equation}
\begin{aligned}
    B_2
    ={}&
    -\beta\log(1-\epsilon)
    -(1-\beta)\log\left(
    1+\frac{\beta}{1-\beta}\epsilon
    \right).
\end{aligned}
\label{eq:rs_gap_B2}
\end{equation}
Expanding $B_2$ around $\epsilon=0$ yields
\begin{equation}
    B_2
    =
    \frac{\beta}{2(1-\beta)}\epsilon^2
    +O(\epsilon^3).
\end{equation}
Consequently,
\begin{equation}
    0\leq\Delta_{\rm OAMP}
    \leq
    \frac{\beta}{2(1-\beta)}\epsilon^2
    +O(\epsilon^3).
    \label{eq:rs_gap_asymptotic}
\end{equation}
Thus, for fixed $0<\beta<1$, the RS potential gap
vanishes at least quadratically as $\rho_1$ approaches
$\gamma(\beta)$. For fixed $\epsilon\in[0,1)$, we also
have $B_2\to0$ as $\beta\to0$.
For $\beta=1$,
\begin{equation}
    B_2=-\log(1-\epsilon)
    =
    \epsilon+O(\epsilon^2),
\end{equation}
which gives a first-order upper bound.

\begin{figure}[t]
    \centering
    \includegraphics[width=3in]{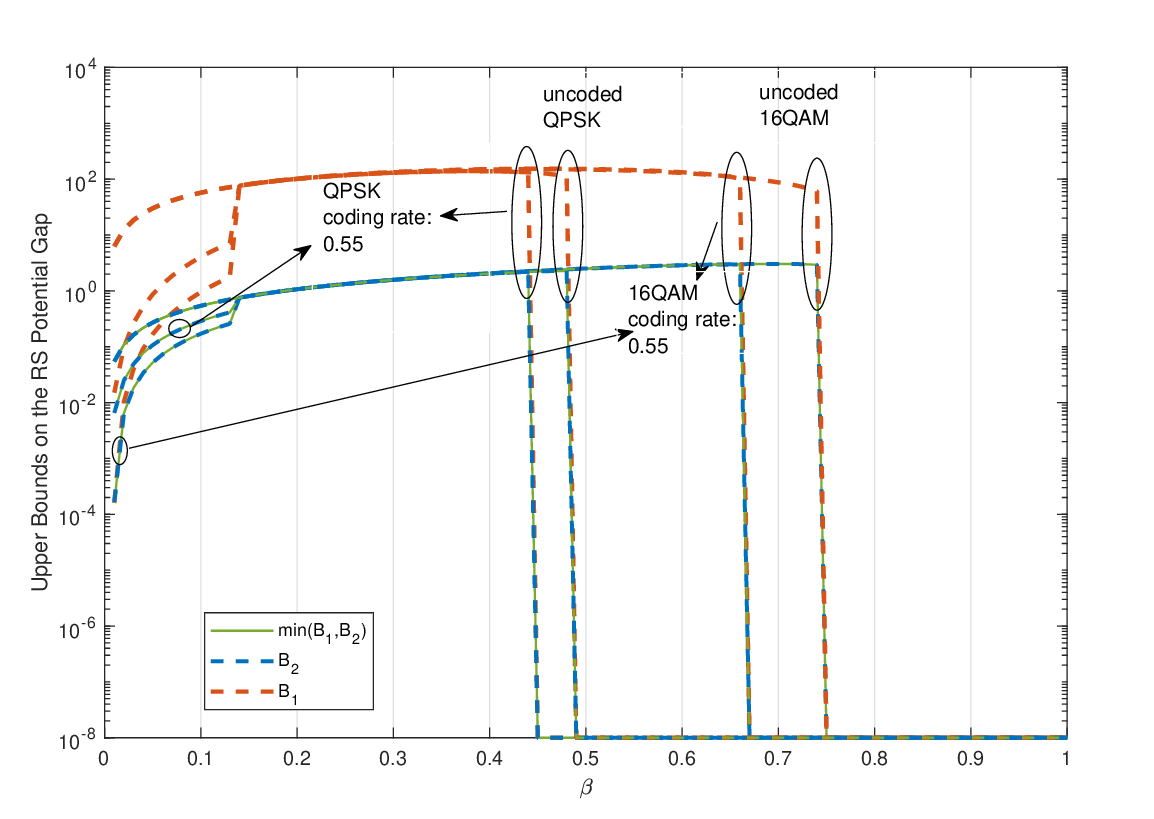}
    \caption{Upper bounds on the potential gap for uncoded
    and coded NLMs at an input SNR of $16$~dB.}
    \label{fig:replica_gap}
\end{figure}

Fig.~\ref{fig:replica_gap} shows that the upper bounds
decrease sharply when OAMP reaches a high-SNR fixed
point close to $\gamma(\beta)$. This decrease occurs
at a smaller $\beta$ for uncoded QPSK than for uncoded
16QAM. The bounds quantify the gap without requiring
the computation of the other fixed points.

The phase-transition boundary therefore identifies
the compression factor at which OAMP moves to a
higher-SNR fixed point with a reduced RS potential gap.
We next use this boundary to guide the joint selection
of compression factor and MCS for reliable transmission.

\subsection{Joint compression factor and MCS Adaptation}

We use the fixed-point analysis to select the compression factor and MCS under a given BLER constraint.

For a given MCS $\mu$, substituting its NLM function
$m_\mu(\rho)$ into \eqref{eq:beta_fixed_point} yields
\begin{equation}
    \beta(\rho,\mu)
    =
    \frac{\rho m_\mu(\rho)}
    {\mathcal Q(\nu_\mu(\rho))},
    \label{eq:coded_beta_design}
\end{equation}
where $\nu_\mu(\rho)=1/m_\mu(\rho)-\rho$.
When $\beta(\rho)$ has a local maximum satisfying Proposition~\ref{prop:compression_transition}, we denote the phase-transition boundary by 
$(\rho_c(\mu),\beta_c(\mu))$.

State evolution models the input to the NLM as a scalar AWGN channel with effective SNR \(\rho\). We therefore use the AWGN BLER curve of each MCS to predict its decoding performance. Let $B_\mu(\rho)$ denote the AWGN BLER of MCS $\mu$.
For a target BLER $\eta$, the minimum required effective SNR is given by
\begin{equation}
    \rho_\eta(\mu)
    =
    \min\{\rho\geq0:B_\mu(\rho)\leq\eta\}.
\end{equation}
To meet the BLER target, the first fixed-point SNR must satisfy $\rho_1(\beta,\mu) \geq \rho_\eta(\mu)$. We therefore choose $\beta$ such that
\begin{equation}
    \beta>\beta(\rho,\mu),
    \quad \forall\,0\leq\rho<\rho_\eta(\mu).
    \label{eq:beta_reliability_condition}
\end{equation}
For an MCS with a phase transition, if $\rho_\eta(\mu)>\rho_c(\mu)$, we must choose $\beta>\beta_c(\mu)$ to meet the BLER target. Otherwise, we can also search below $\beta_c(\mu)$ for a smaller compression factor that meets the BLER target. 

For MCS $\mu\in\mathcal M$ with code rate $R_{{\rm c},\mu}$
and constellation $\mathcal S_\mu$, let
$r_\mu=R_{{\rm c},\mu}\log_2|\mathcal S_\mu|$
denote the coded modulation rate.
An MCS with lower-order modulation may support more input symbols and achieve a higher SE under the same BLER constraint.
We therefore jointly optimize the compression factor and MCS as
\begin{equation}
    \max_{0<\beta\leq1,\,\mu\in\mathcal M}
    \frac{r_\mu}{\beta}
    \quad \mathrm{s.t.}\quad
    B_\mu\bigl(\rho_1(\beta,\mu)\bigr)\leq\eta,
    \label{eq:joint_beta_mcs}
\end{equation}
where $\rho_1(\beta,\mu)$ is the effective SNR at the first fixed point. Since the SE increases as \(\beta\) decreases, we seek the smallest compression factor that meets the BLER constraint. The phase-transition analysis helps exclude compression factors that cannot provide the required effective SNR, and state evolution is used to evaluate the remaining candidates. 
In practice, we restrict $N$ to the supported integer values and set $\beta=N_f/N$. When the phase-transition boundary exists, we use it to narrow the search range of $\beta$. We use state evolution to check whether each candidate meets the BLER constraint.

\section{Statistical-Channel Analysis and Adaptive Compression Design}

The optimal compression factor and MCS generally vary across channel realizations. When channel statistics are available, we can select these parameters using the limiting channel eigenvalue distribution. We derive the limiting LM function and the asymptotic distribution of the critical compression factor. For i.i.d. Rayleigh MIMO channels, these quantities can be evaluated using the ordered eigenvalue distributions of Wishart matrices. 

\subsection{LM Function and Phase Transition Under Channel Statistics}

For a given spatial layer, let $F^{N_f}_{\mathbf R}$
denote the empirical CDF defined in \eqref{eq:ecdf}.
For fixed antenna dimensions and compression factor $\beta$,
we assume that $F^{N_f}_{\mathbf R}$ converges to a
deterministic CDF $F_{\mathbf R}$ as $N_f\to\infty$.
Let $G_{\mathbf R}$ denote the limiting CDF of the squared
channel gains on this layer. The limiting eigenvalue distribution of $\mathbf R$ is
\begin{equation}
    {\rm d}F_{\mathbf R}
    =
    (1-\beta)\delta_0+\beta\,{\rm d}G_{\mathbf R},
\end{equation}
where $\delta_0$ denotes the unit point mass at zero.
As $N_f$ increases, the LM function converges to
\begin{equation}
\begin{aligned}
\overline{\tau}_{\rm L}(\nu;\beta)
&=
\frac{1-\beta}{\nu}
+
\beta\int_0^\infty
\frac{1}{\nu+{\rm snr}x}\,{\rm d}G_{\mathbf R}(x)\\
&=
\frac{1-\beta\overline{\mathcal Q}(\nu)}{\nu},
\end{aligned}
\label{eq:statistical_LM_transfer}
\end{equation}
where
\begin{equation}
\overline{\mathcal Q}(\nu)
=
\int_0^\infty
\frac{{\rm snr}x}{\nu+{\rm snr}x}
\,{\rm d}G_{\mathbf R}(x).
\label{eq:statistical_Q}
\end{equation}
The first term in \eqref{eq:statistical_LM_transfer}
comes from the zero eigenvalues introduced by compression.
The integral averages the LM response over the squared channel gains.

Replacing $\mathcal Q(\nu)$ in \eqref{eq:beta_fixed_point} with its statistical limit $\overline{\mathcal Q}(\nu)$, we obtain
\begin{equation}
\overline{\beta}(\rho)
=
\frac{\rho m_{\mathcal S}(\rho)}
{\overline{\mathcal Q}(\nu(\rho))},
\label{eq:statistical_beta_fixed_point}
\end{equation}
subject to $\nu(\rho)>0$ and $0<\overline{\beta}(\rho)\leq1$. The first nondegenerate local maximum of $\overline{\beta}(\rho)$ gives the phase-transition boundary based on channel statistics.

To study the variation of $\mathcal Q(\nu)$ across channel realizations, we define
\begin{equation}
q_k(\nu)
\triangleq
\frac{{\rm snr}\lambda_k^2}
{\nu+{\rm snr}\lambda_k^2}.
\end{equation}
Since $\mathcal Q(\nu)=N_f^{-1}\sum_{k=1}^{N_f}q_k(\nu)$ (cf.\ \eqref{eq:instantaneous_Q}), its variance is given by
\begin{equation}
\operatorname{Var}[\mathcal Q(\nu)]
=
\frac{1}{N_f^2}
\sum_{k=1}^{N_f}
\sum_{\ell=1}^{N_f}
\operatorname{Cov}\bigl(q_k(\nu),q_\ell(\nu)\bigr).
\label{eq:statistical_Q_variance}
\end{equation}
The cross-covariance terms in \eqref{eq:statistical_Q_variance} account for the frequency correlation among subcarriers.

This frequency correlation can be mitigated to yield effectively i.i.d. subcarrier channels. Consider a frequency-domain block-fading model in which the channel matrix remains constant over each block of $L_c$ consecutive subcarriers and is i.i.d. across blocks. Here, $L_c$ represents the coherence bandwidth in units of subcarrier spacing. As the number of independent blocks grows, the empirical CDF of the squared channel gains $\lambda_k^2$ on each spatial layer converges almost surely to the corresponding marginal CDF $G_{\mathbf R}$. By interleaving $L_c$ codewords in frequency, each codeword is assigned one subcarrier per block, with consecutive subcarriers spaced by $L_c$. Each codeword thus experiences $N_f$ independent channel realizations across its $N_f$ subcarriers. A related frequency-interleaving mechanism is supported in 5G NR via interleaved virtual-to-physical resource block mapping~\cite{38214}.

Under this model, the squared channel gains $\lambda_k^2$ experienced by each codeword are i.i.d.\ with CDF $G_{\mathbf R}$. Consequently, the cross-covariance terms in \eqref{eq:statistical_Q_variance} vanish, yielding
\begin{equation}
\operatorname{Var}[\mathcal Q(\nu)]
=
\frac{\sigma_{\mathcal Q}^2(\nu)}{N_f},
\label{eq:statistical_Q_variance_scaling}
\end{equation}
where
\begin{equation}
\sigma_{\mathcal Q}^2(\nu)
=
\int_0^\infty
\left(
\frac{{\rm snr}x}{\nu+{\rm snr}x}
\right)^2
\,{\rm d}G_{\mathbf R}(x)
-
\overline{\mathcal Q}^2(\nu).
\label{eq:statistical_Q_variance_iid}
\end{equation}
For any fixed $\nu>0$, the summands $q_k(\nu)$ are bounded and hence have finite variance. By the central limit theorem, $\mathcal Q(\nu)$ is asymptotically Gaussian as $N_f\to\infty$, with mean $\overline{\mathcal Q}(\nu)$ and variance $\sigma_{\mathcal Q}^2(\nu)/N_f$, i.e.,
\begin{equation}
\mathcal Q(\nu)
{\sim}
\mathcal N\left(
\overline{\mathcal Q}(\nu),
\frac{\sigma_{\mathcal Q}^2(\nu)}{N_f}
\right).
\label{eq:statistical_Q_fluctuation}
\end{equation}
We use this distribution to derive the asymptotic distribution of the critical compression factor.

\begin{proposition}
\label{prop:statistical_beta_fluctuation}
Under the i.i.d.\ subcarrier assumption and the conditions
of Proposition~\ref{prop:compression_transition}, let
$\overline{\rho}_c$ denote the first nondegenerate local
maximizer of $\overline{\beta}(\rho)$
(cf. \eqref{eq:statistical_beta_fixed_point}), and define
$\overline{\beta}_c=\overline{\beta}(\overline{\rho}_c)$
and $\overline{\nu}_c=\nu(\overline{\rho}_c)$.
Assume that $0<\overline{\beta}_c<1$ and $\overline{\nu}_c>0$.
Suppose the instantaneous critical point exists with probability tending to one and converges in probability to $\overline{\rho}_c$.
Then,
\begin{equation}
\begin{aligned}
\beta_c
={}&\overline{\beta}_c
-\frac{\overline{\beta}_c}
{\overline{\mathcal Q}(\overline{\nu}_c)}
\left[
\mathcal Q(\overline{\nu}_c)
-\overline{\mathcal Q}(\overline{\nu}_c)
\right]
+o_p(N_f^{-1/2}).
\end{aligned}
\label{eq:beta_c_first_order}
\end{equation}
Consequently, $\sqrt{N_f}(\beta_c-\overline{\beta}_c)$
converges in distribution to a zero-mean Gaussian random
variable with variance
\begin{equation}
V_{\beta_c}
=
\frac{\overline{\beta}_c^{\,2}}
{\overline{\mathcal Q}^2(\overline{\nu}_c)}
\sigma_{\mathcal Q}^2(\overline{\nu}_c).
\label{eq:beta_c_asymptotic_variance}
\end{equation}
\end{proposition}
\begin{proof}
See Appendix \ref{proof_statistic}.
\end{proof}

To first order, the variation in $\beta_c$ is determined by the variation in $\mathcal Q(\overline{\nu}_c)$, while the shift in $\rho_c$ contributes only at second order. The limiting critical compression factor and its asymptotic variance can therefore be obtained from the channel eigenvalue distribution.

\subsection{Rayleigh Fading Channel Analysis}

Consider an i.i.d.\ Rayleigh fading MIMO-OFDM channel,
where the entries of each subcarrier channel matrix
$\mathbf H_k\in\mathbb C^{N_r\times N_t}$ are independently
distributed as $\mathcal{CN}(0,1)$ across antennas and
subcarriers. Let $N_s=\min(N_t,N_r)$ and
$q=\max(N_t,N_r)$. The $N_s$ nonzero eigenvalues of
$\mathbf H_k^{\rm H}\mathbf H_k$, denoted by
$\sigma_{k,1}^2\geq\cdots\geq\sigma_{k,N_s}^2$,
have the eigenvalue distribution of an
$N_s\times N_s$ complex Wishart matrix with $q$
degrees of freedom. The joint PDF of these ordered eigenvalues,
defined on $x_1\geq x_2\geq\cdots\geq x_{N_s}\geq0$,
is given by
\begin{equation}
\begin{aligned}
 & f(x_1,\ldots,x_{N_s})
= \\
&C_{N_s,q}\,
\exp\!\Bigl(-\sum_{i=1}^{N_s}x_i\Bigr)
\prod_{i=1}^{N_s}x_i^{\,q-N_s}
\prod_{1\leq i<j\leq N_s}(x_i-x_j)^2,
\label{eq:wishart_joint_pdf}  
\end{aligned}
\end{equation}
where
\begin{equation}
C_{N_s,q}
=
\frac{1}
{\displaystyle\prod_{j=1}^{N_s}
\Gamma(j)\,\Gamma(q-N_s+j)},
\label{eq:wishart_constant}
\end{equation}
and $\Gamma(n) = (n-1)!$ denotes the Gamma function.

Let $p_i(x)$ denote the marginal PDF of the $i$-th largest
squared singular value $\sigma_{k,i}^2$ obtained from
\eqref{eq:wishart_joint_pdf}. For the uniform power allocation,
the squared effective gain is $\lambda_{k,i}^2=\sigma_{k,i}^2$.
Since the channel matrices are i.i.d.\ across subcarriers,
the empirical CDF in \eqref{eq:ecdf}
for layer $i$ converges almost surely as $N_f\to\infty$ to
\begin{equation}
G_{\mathbf R_i}(x)=\int_0^{x} p_i(t)\,{\rm d}t,\quad x\geq 0.
\label{eq:wishart_marginal_cdf}
\end{equation}
Substituting $p_i(x)$ into \eqref{eq:statistical_Q} and
\eqref{eq:statistical_Q_variance_iid} gives
\begin{equation}
\overline{\mathcal Q}_i(\nu)
=
\int_0^\infty
\frac{{\rm snr}\,x}{\nu+{\rm snr}\,x}
p_i(x)\,{\rm d}x,
\label{eq:wishart_mean_Q}
\end{equation}
and
\begin{equation}
\begin{aligned}
\sigma_{\mathcal Q,i}^2(\nu)
={}&
\int_0^\infty
\left(
\frac{{\rm snr}\,x}{\nu+{\rm snr}\,x}
\right)^2
p_i(x)\,{\rm d}x
-\overline{\mathcal Q}_i^2(\nu).
\end{aligned}
\label{eq:wishart_variance_Q}
\end{equation}
Under the conditions of
Proposition~\ref{prop:statistical_beta_fluctuation}, the
critical compression factor of layer $i$ is approximately Gaussian for large-$N_f$
with
\begin{equation}
\beta_{c,i}^{(N_f)}
{\sim}
\mathcal N\left(
\overline{\beta}_{c,i},
\frac{V_{\beta_c,i}}{N_f}
\right),
\label{eq:wishart_beta_c_distribution}
\end{equation}
where $\overline{\beta}_{c,i}$ and $V_{\beta_c,i}$
are obtained from \eqref{eq:wishart_mean_Q} and
\eqref{eq:wishart_variance_Q}.
The predicted standard deviation is $\sqrt{V_{\beta_c,i}/N_f}$.

\begin{figure}
    \centering
    \includegraphics[width=1.0\linewidth]{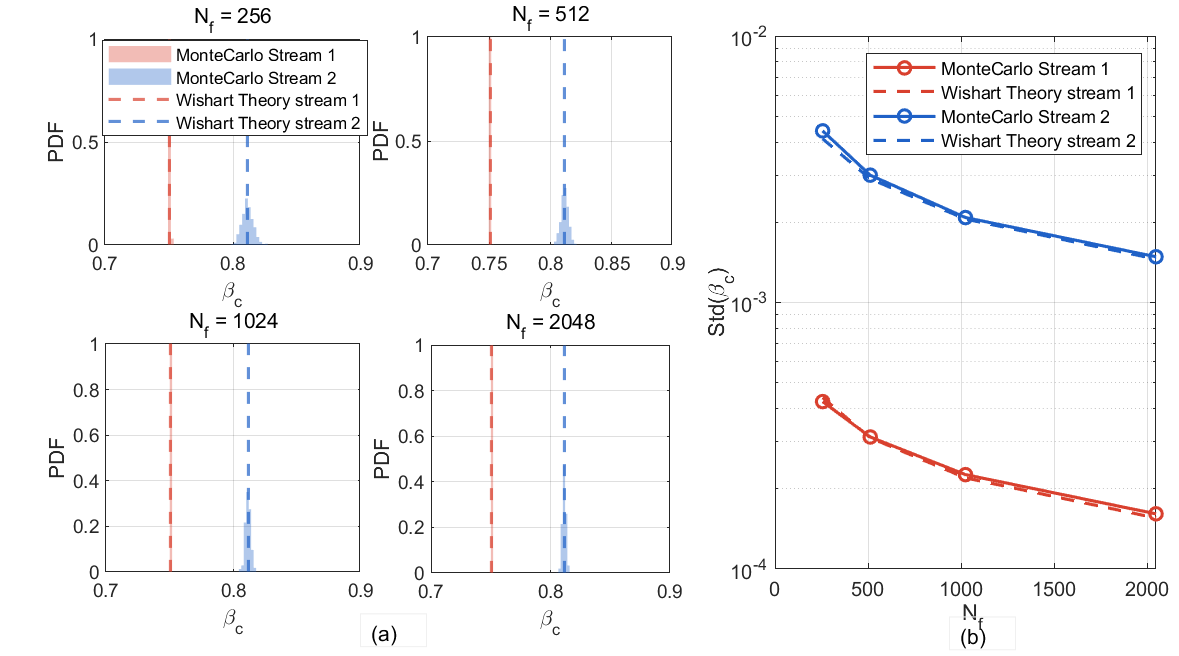}
    \caption{(a) Empirical distributions of $\beta_c$ for different numbers of subcarriers $N_f$. The dashed lines indicate the theoretical values obtained from Wishart statistics. (b) Standard deviation of $\beta_c$ versus $N_f$. Monte Carlo results are obtained from $1,000$ independent channel realizations with $N_t=4, N_r=2$.}
    \label{fig:4T2R_rayleigh_beta_vary}
\end{figure}

In Fig.~\ref{fig:4T2R_rayleigh_beta_vary}(a), we consider uncoded 16QAM at an input SNR of
$16$~dB with $P_1=P_2=1/2$. The empirical
distributions concentrate around $0.751$ and $0.812$ for the
stronger and weaker layers, respectively, as $N_f$ increases. By Proposition~\ref{prop:statistical_beta_fluctuation} the standard deviation of $\beta_c$ decreases proportionally to $N_f^{-1/2}$, as as shown in 
Fig.~\ref{fig:4T2R_rayleigh_beta_vary}(b). The standard deviation is about ten times larger for the weaker layer than for the stronger layer.

\subsection{Joint Compression and MCS Design Using Channel Statistics}

Unlike instantaneous channel adaptation, statistical
adaptation selects a common compression factor and MCS
across channel realizations. For each MCS, we follow Section IV-C using the limiting critical compression factor $\overline{\beta}_c$
to guide the search for $\beta$.

For each layer and input SNR, the joint optimization
problem is formulated as
\begin{equation}
    \max_{0<\beta\leq1,\,\mu\in\mathcal M}
    \frac{r_\mu}{\beta}
    \quad \mathrm{s.t.}\quad
    \mathbb E_{\mathbf H}\!\left[
        B_\mu\bigl(\rho_1(\beta,\mu;\mathbf H)\bigr)
    \right]\leq\eta,
    \label{eq:statistical_joint_beta_mcs}
\end{equation}
where $\rho_1(\beta,\mu;\mathbf H)$ denotes the effective
SNR attained by OAMP state evolution for channel
realization $\mathbf H$.
We run state evolution with the limiting LM function in \eqref{eq:statistical_LM_transfer} to obtain the effective SNR and approximate the average BLER in  \eqref{eq:statistical_joint_beta_mcs}.

\textit{Discussion:} Compared with global RM scheme in \cite{liuRandomMultiplexing2026}, the proposed layered RM offers two key advantages. First, by mixing symbols across all spatial layers, global RM requires a common compression ratio and MCS across spatial modes with different channel gains, forfeiting layer-specific adaptation. In contrast, layered RM exploits the channel disparities among ordered spatial modes by independently tailoring the compression ratio and MCS to each layer. Second, the cross-layer mixing in global RM entails higher-dimensional space-frequency transformations and joint OAMP detection. In contrast, per-subcarrier SVD precoding in the proposed scheme preserves spatial-layer decoupling, allowing per-layer OAMP detection over parallel, lower-dimensional subproblems. Consequently, linear equalization reduces to diagonal operations in the eigen-domain, avoiding large matrix inversions. The resulting performance and complexity trade-offs are further evaluated in Section~VI.

\section{Numerical Results}

\subsection{Replica MI}

We compare the RS SE of layered RM-MIMO-OFDM and conventional MIMO-OFDM with QPSK inputs. We consider a MIMO-OFDM channel
$\{\mathbf H_k\}_{k=1}^{N_f}$ (cf. \eqref{eq:precoding}) with 
$L$ resolvable paths and $N_f$ subcarriers. We adopt the
Saleh-Valenzuela (S-V) mmWave channel model
\cite{huParametricMIMOOFDMChannel2025a}, with $L=10$,
while the remaining channel parameters are generated
according to the 3GPP TR 38.901 specification
\cite{38901}. Unless otherwise specified, we set
$N_f=2048$. The input SNR is defined as
$10\log_{10}(P/N_0)$ dB with $N_0$ is the noise power of each layer.

\begin{figure}
    \centering
    \includegraphics[width=0.85\linewidth]{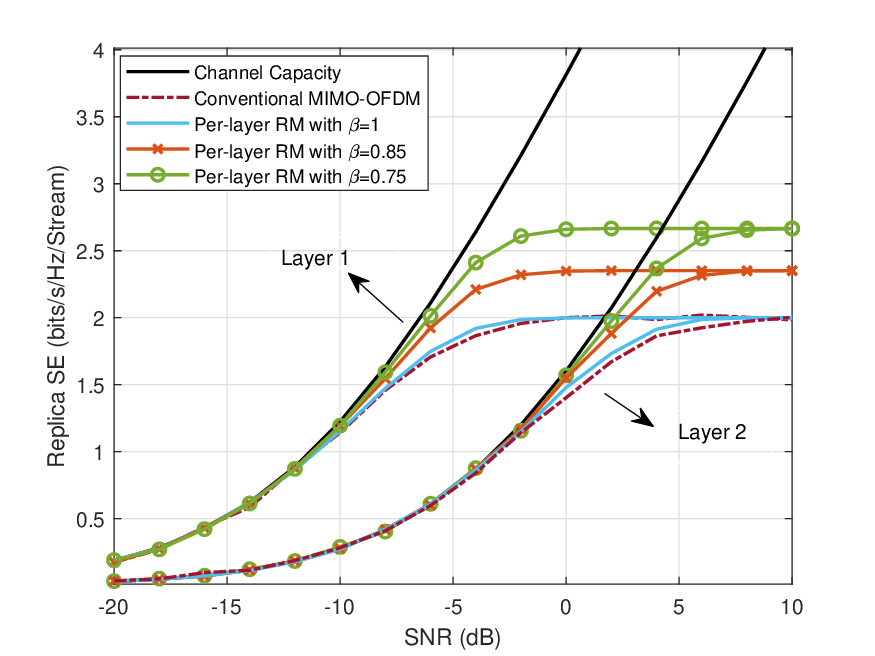}
    \caption{Replica SE of a $2\times16$ MIMO system
    with $N_s=2$ spatial layers and QPSK signaling.}
    \label{fig:MI}
\end{figure}

Fig.~\ref{fig:MI} illustrates the replica SE of two spatial layers in a \(2\times16\) MIMO system with QPSK signaling with $P=2$. With $\beta = 1$, RM mixes modulation symbols across subcarriers without changing the number of input symbols. With $\beta<1$, more modulation symbols are mapped onto the same subcarriers, increasing the input entropy per subcarrier to \(\log_2|\mathcal S|/\beta\) for uniform inputs. Both effects help reduce the gap to the Gaussian-input capacity. Since the two layers have different channel gains, they may benefit from different compression factors and MCSs. The replica SE thus provides an information-theoretic benchmark for the practical coded transmission schemes investigated in the following subsections.

\subsection{Performance With Instantaneous Channel Adaptation}

We compare four transmission schemes over individual realizations of the S–V multipath channel with $P=N_t$. Conventional SVD-MIMO-OFDM and both layered RM schemes adapt the MCS independently on each spatial layer.
In these figures, layered RM with fixed $\beta$ uses
$\beta=1$, while layered RM with adaptive $\beta$
jointly selects $\beta$ and MCS. Global RM  mixes symbols across spatial layers and subcarriers
\cite{liuRandomMultiplexing2026}. Since the layered RM with fixed $\beta$ exhibits performance similar to that of IFDM \cite{chiInterleaveFrequencyDivision2024}, we omit the IFDM results here.
The Gaussian-input rate under equal power allocation
across spatial layers and subcarriers serves as the
theoretical benchmark. The available MCSs include QPSK, 16QAM, and 64QAM,
with coding rates ranging from $0.10$ to $0.95$ for
QPSK, $0.50$ to $0.95$ for 16QAM, and $0.65$ to
$0.95$ for 64QAM, all in increments of $0.05$.
The LDPC code structure follows the 3GPP TS 38.212
specification~\cite{38212}. We consider $L=10$ resolvable paths and $N_f=2048$
subcarriers, with a target BLER of $\eta=10^{-3}$
for all transmission schemes. 

\begin{figure}
    \centering
    \includegraphics[width=1.0\linewidth]{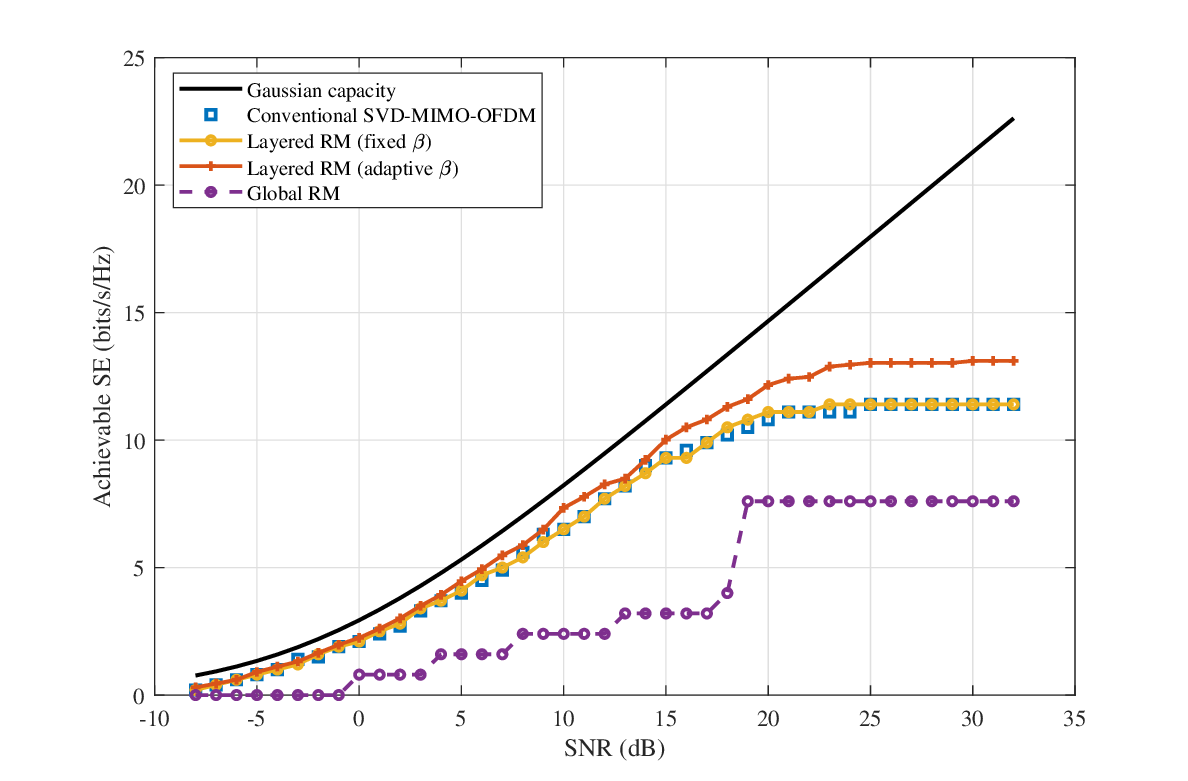}
    \caption{Instantaneous SE versus input SNR for a single fixed S--V channel realization with $N_t=4$,
$N_r=2$, $L=10$, and $N_f=2048$.}
    \label{fig:4T2R_SE}
\end{figure}

\begin{figure}
    \centering
    \includegraphics[width=1.0\linewidth]{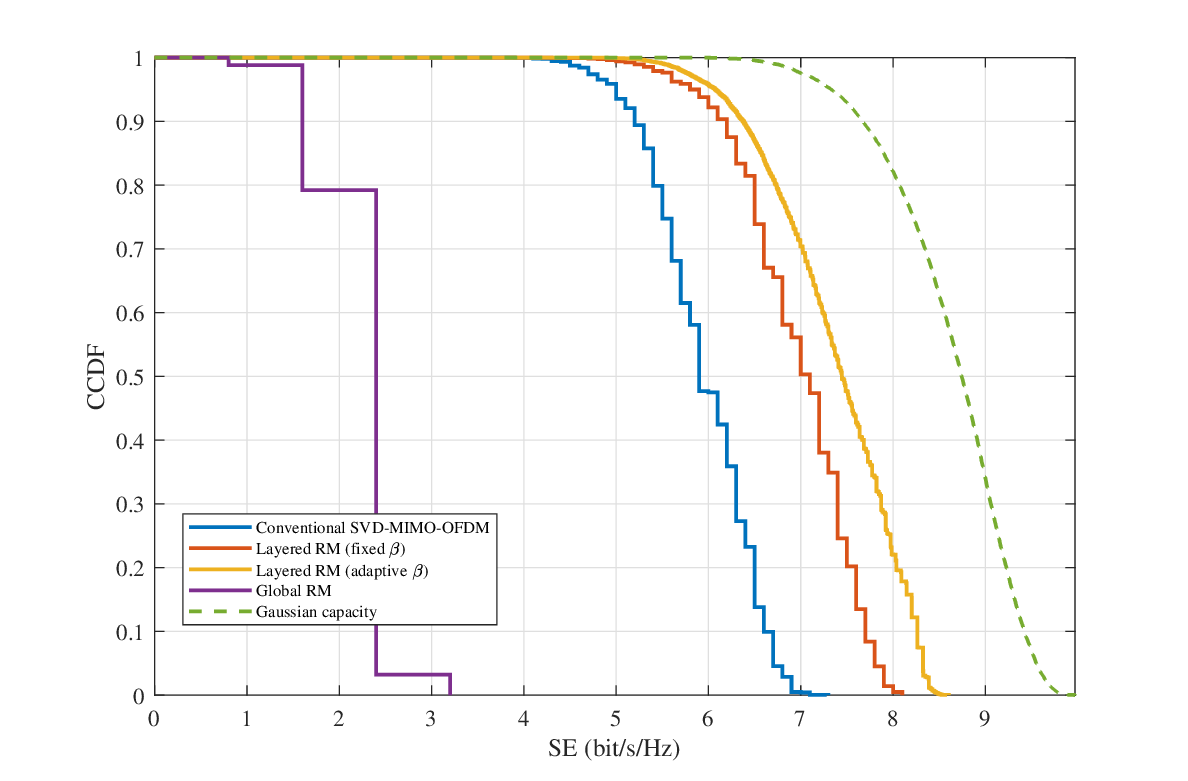}
    \caption{Empirical CCDF of the instantaneous SE over
$10{,}000$ independent S--V channel realizations at
an input SNR of $12$~dB with $N_t=4$, $N_r=2$,
$L=10$, and $N_f=2048$.}
    \label{fig:4T2R_CCDF}
\end{figure}

\begin{figure}
    \centering
    \includegraphics[width=1.0\linewidth]{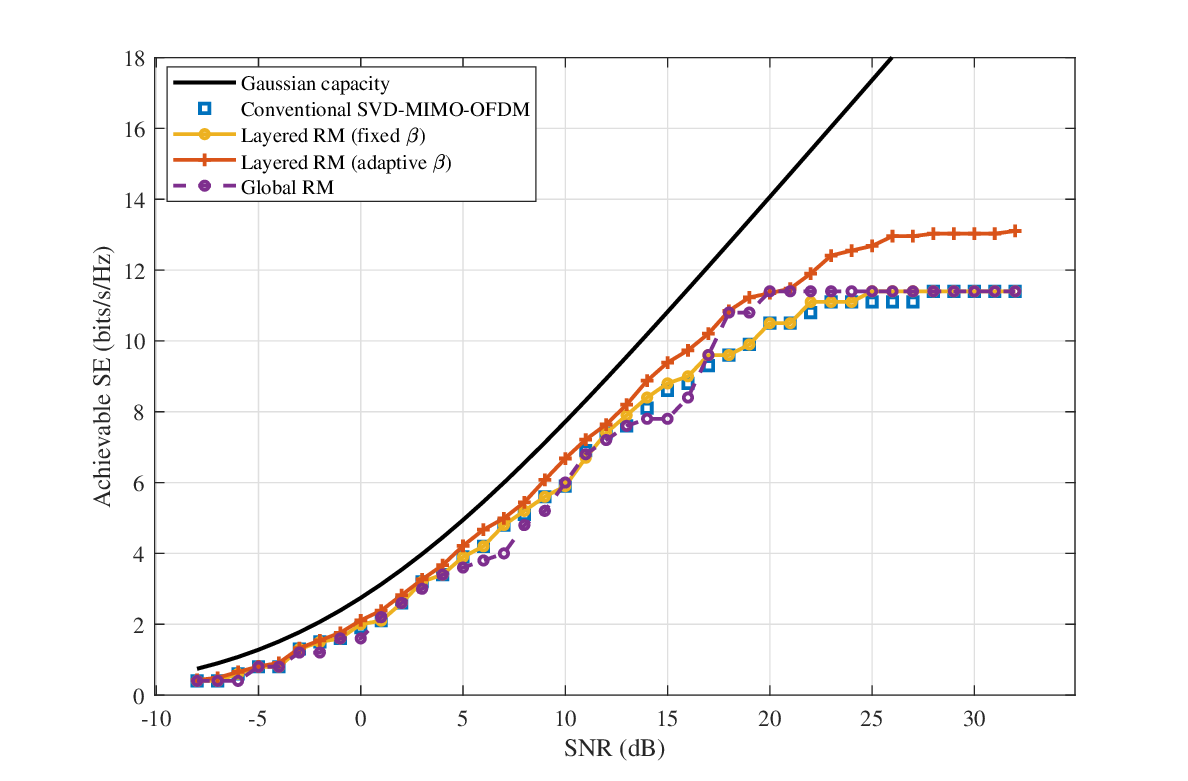}
    \caption{Instantaneous SE versus input SNR for a
single fixed S--V channel realization with $N_t=2$,
$N_r=4$, $L=10$, and $N_f=2048$.}
    \label{fig:2T4R_SE}
\end{figure}

\begin{figure}
    \centering
    \includegraphics[width=1.0\linewidth]{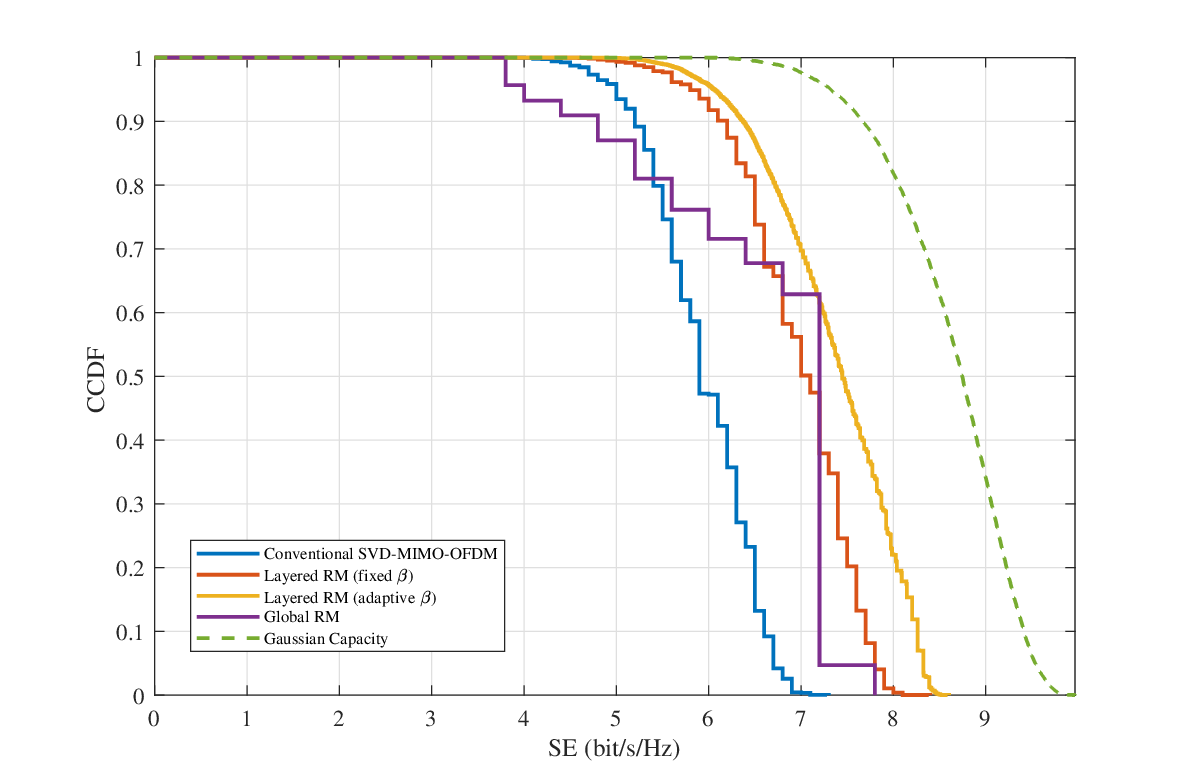}
    \caption{Empirical CCDF of the instantaneous SE over
$10{,}000$ independent S--V channel realizations at
an input SNR of $12$~dB with $N_t=2$, $N_r=4$,
$L=10$, and $N_f=2048$.}
    \label{fig:2T4R_CCDF}
\end{figure}

\begin{figure}
    \centering
    \includegraphics[width=1.0\linewidth]{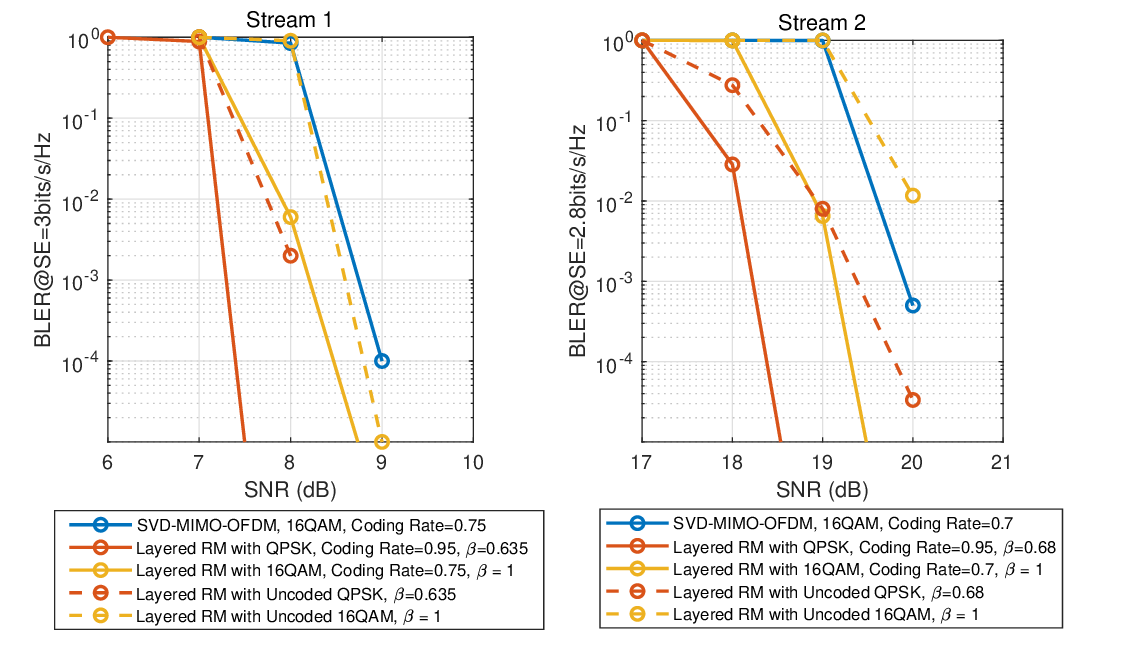}
    \caption{Layered RM-OAMP BLER performance in a MIMO-OFDM
    system with $N_t=2$, $N_r=2$, and $N_f=2048$.}
    \label{fig:2T4R_BLER}
\end{figure}

We use the uncoded NLM for OAMP in Figs.~\ref{fig:4T2R_SE} and \ref{fig:2T4R_SE}. Fig. \ref{fig:2T4R_BLER} compares the BLER with and without decoder feedback.
Guided by the phase-transition analysis, we set the starting point of the search for the compression factor for joint per-layer adaptation to $0.45$ for QPSK, $0.65$ for 16QAM, and $0.75$ for 64QAM, all with a searching step size of $0.001$. 
For each candidate $\tilde{\beta}$, we set
$N=\lfloor N_f/\tilde{\beta}\rfloor$ and use the resulting
compression factor $\beta=N_f/N$ for both state evolution
and SE evaluation. In both channel realizations, joint adaptation achieves higher SE than MCS adaptation alone at medium and high SNRs. At high SNR, the two schemes with one input symbol per subcarrier approach the maximum SE of $11.4$ bits/s/Hz supported by the available MCSs. Layered RM with adaptive $\beta$ increases the SE to approximately $13.1$ bits/s/Hz under the same predicted BLER constraint. 
These results demonstrate the benefit of jointly adapting
the compression factor and MCS of each spatial layer.
Furthermore, the performance of Global RM depends
strongly on the antenna configuration. When $N_t>N_r$, the global RM system contains
$(N_t-N_r)N_f$ structural zero eigenvalues in
its Gram matrix. This rank deficiency affects
the LM function and can limit the effective SNR reached by OAMP.

Figs.~\ref{fig:4T2R_CCDF} and \ref{fig:2T4R_CCDF} show the complementary cumulative distribution functions (CCDFs) of the instantaneous SE at an input SNR of $12$ dB, obtained from $10,000$ independent channel realizations for each antenna configuration. In both configurations, the CCDF of the proposed
scheme lies above those of conventional MIMO-OFDM
and fixed-loading layered RM over a range of SE
thresholds. For example, near $7.5$~bits/s/Hz,
the CCDF is approximately $0.48$ for the proposed
scheme and $0.20$--$0.25$ for fixed-loading
layered RM. The performance loss of Global RM
is particularly pronounced for $N_t>N_r$.

Fig.~\ref{fig:2T4R_BLER} compares the BLER of each spatial layer for a fixed channel with $N_t=N_r=2$. All schemes use channel coding, but the uncoded NLM operates without decoder feedback in the OAMP process. Conventional
SVD-MIMO-OFDM employs 16QAM with coding rates of
$0.75$ and $0.70$ for the two spatial layers,
corresponding to SEs of $3$ and $2.8$ bits/s/Hz,
respectively. RM-OAMP uses QPSK with a coding rate of $0.95$ with 
$\beta=0.635$ and $\beta=0.68$ for the two layers,
respectively, giving nominal SEs of approximately $3$ and
$2.8$~bits/s/Hz.

For QPSK signaling, incorporating decoder
feedback into the NLM provides approximately
$1$~dB of SNR gain near the target BLER. 
By comparison, RM-OAMP with 16QAM and $\beta=1$
exhibits BLER performance close to that of conventional
SVD-MIMO-OFDM. These results show that joint compression factor and MCS adaptation can improve the BLER performance at a given SE. Incorporating decoder feedback into OAMP provides further gains.

\subsection{Performance in Statistical Channels}

We set the average BLER target to $10^{-3}$ and first consider
Rayleigh MIMO channels with unit total transmit power $P = N_t$ per subcarrier
and equal power allocation. 
\begin{subequations}
    \begin{align}
        p_1(x)
        &=
        \left(
        \frac{x^4}{6}-x^3+2x^2
        \right)e^{-x}-
        \left(
        \frac{x^4}{6}+x^3+2x^2
        \right)e^{-2x},\\
        p_2(x)
        &=
        \left(
        \frac{x^4}{6}+x^3+2x^2
        \right)e^{-2x}.
    \end{align}
    \label{eq:wishart}
\end{subequations}

For the considered $N_t=4$ and $N_r=2$ configuration,
the normalization constant obtained from
\eqref{eq:wishart_joint_pdf} is $C_{2,4}=1/12$,
yielding the densities of $\sigma_{k,1}^2$ and
$\sigma_{k,2}^2$ in \eqref{eq:wishart}.

\begin{figure}
    \centering
    \includegraphics[width=1.0\linewidth]{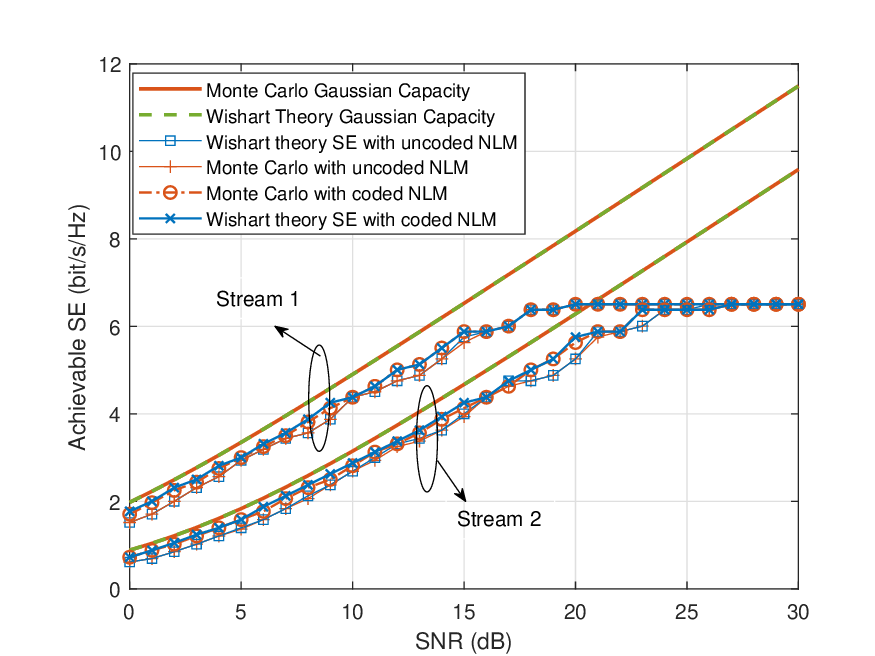}
    \caption{Achievable SE of two spatial layers in a
    Rayleigh MIMO channel with $N_t=4$ and $N_r=2$.}
    \label{fig:statistical_SE}
\end{figure}

Fig.~\ref{fig:statistical_SE} compares two designs optimized
independently for each layer. The Wishart-based design evaluates
the BLER at the effective SNR obtained by state evolution using
the densities in \eqref{eq:wishart}. The Monte Carlo benchmark
averages the predicted BLER of each candidate over $5000$
independent channel realizations. At $20$~dB, the SE of the stronger layer nearly
saturates at $6.5$ bits/s/Hz, whereas that of
the weaker layer continues to increase. The two methods yield similar optimized SEs for both uncoded and coded NLMs.

Since each spatial layer after SVD precoding and combining is equivalent to a SISO-OFDM channel, we further consider the single-antenna case to quantify the additional shaping gain achieved by adapting the compression factor together with the MCS.
We adopt a frequency-selective S--V channel with $L=10$ resolvable paths and $N_f=1024$ subcarriers. 
We compare the proposed scheme with conventional OFDM and Global RM, where Global RM applies a common
transform across the transmit dimensions and adapts
the MCS with a fixed compression factor. 

\begin{figure}
    \centering
    \includegraphics[width=1.0\linewidth]{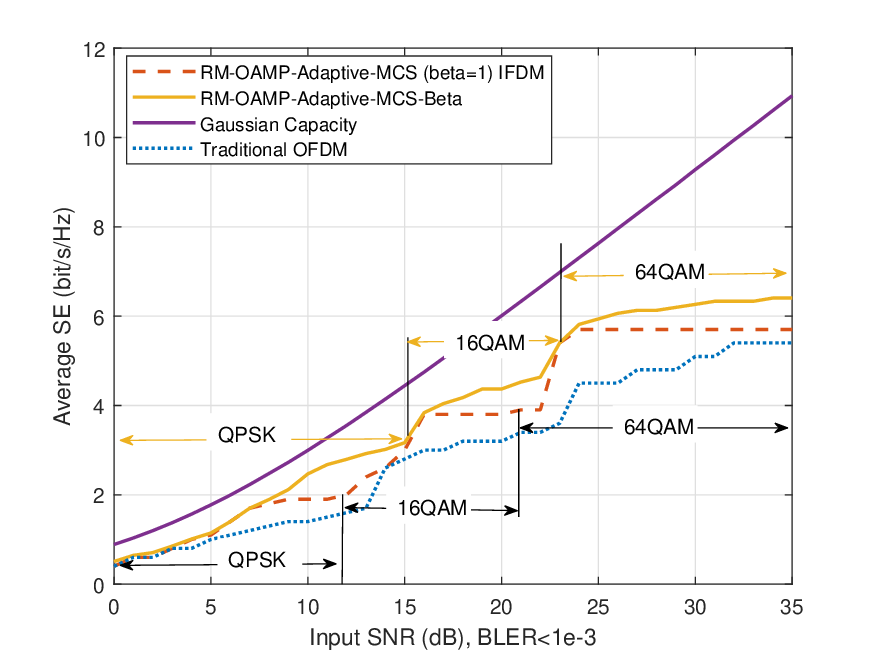}
    \caption{Achievable SE for SISO-OFDM transmission
    with $L=10$ resolvable paths and $N_f=1024$
    subcarriers.}
    \label{fig:SISOSE}
\end{figure}

\begin{figure}
    \centering
    \includegraphics[width=1.0\linewidth]{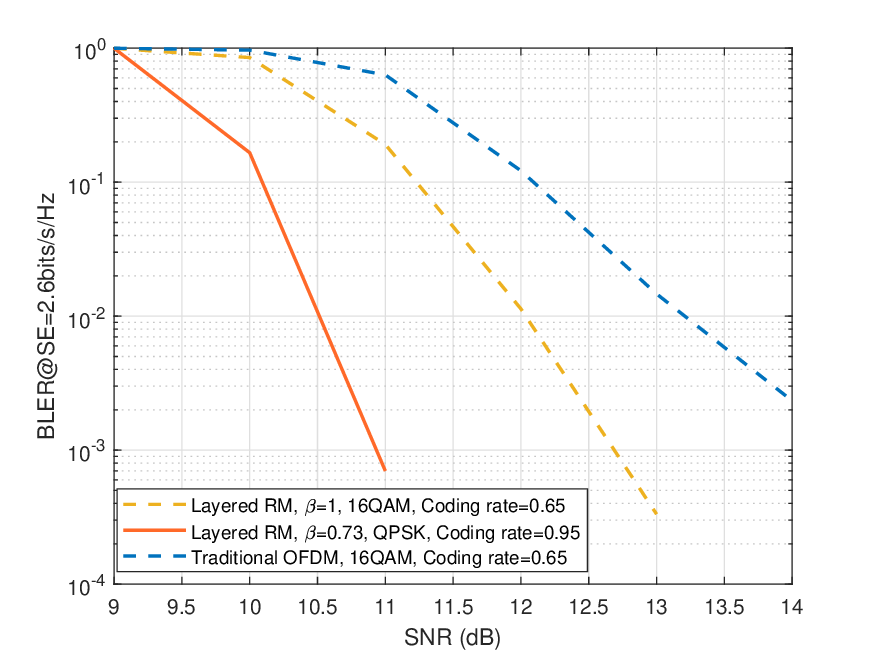}
    \caption{BLER performance for SISO-OFDM transmission
    with $L=10$ resolvable paths and $N_f=1024$
    subcarriers.}
    \label{fig:SISOBLER}
\end{figure}

Fig.~\ref{fig:SISOSE} presents the achievable SE under
an average BLER constraint of $10^{-3}$. For each
input SNR, a fixed pair $(\beta,\mu)$ is selected
based on the channel statistics and applied across
all channel realizations. The proposed layered RM
scheme with joint adaptation outperforms conventional
OFDM and Global RM, particularly in the medium-to-high
SNR regime. At high SNR, it achieves approximately
$6.4$ bits/s/Hz, compared with approximately
$5.4$ bits/s/Hz for conventional OFDM. These results show that adapting $\beta$ and the MCS using channel statistics alone can improve the SE.

Finally, Fig.~\ref{fig:SISOBLER} compares the BLER
performance of different schemes at a common SE of
$2.6$ bits/s/Hz. Conventional OFDM and IFDM
($\beta=1$) employ 16QAM with a coding rate of $0.65$.
The proposed scheme instead uses QPSK with a coding
rate of $0.95$ and $\beta=0.73$, achieving the same
SE. At a target BLER of $10^{-3}$, the proposed
scheme provides approximately $2$ dB of SNR gain
over IFDM. This result further confirms that statistical
joint compression factor and MCS adaptation can improve
decoding reliability while maintaining the target SE.

\section{Conclusion}
This paper studied layered RM-MIMO-OFDM with adaptive symbol loading. By adjusting the compression factor, more modulation symbols can be mapped onto the same subcarriers without increasing the average transmit power. We analyzed how the compression factor affects the RS potential and the fixed points of OAMP state evolution, derived upper bounds on the RS potential gap, and determined the critical compression factor at which the low-SNR branch disappears. For statistical channels, we derived the asymptotic distribution of the critical compression factor and obtained the limiting LM function for i.i.d. Rayleigh MIMO channels. We used these results to jointly optimize the compression factor and MCS under a BLER constraint evaluated using state evolution. State-evolution results corroborated that joint adaptation supports higher transmission rates than MCS adaptation alone. Coded transmission simulations showed that transmitting more lower-order modulation symbols can improve decoding reliability at comparable SEs.
\appendices
\section{Proof of Theorem~\ref{thm:replica_capacity}}
\label{app:proof_thm_replica_capacity}

For the model in \eqref{eq:system_model}, define the partition
function
\begin{equation}
 Z(\mathbf y)
 =\int \exp\!\bigl(-{\rm snr}\|\mathbf y-\mathbf A\mathbf x\|^2\bigr)
       \,{\rm d}P_{\mathbf s}(\mathbf x).
 \label{eq:app_partition}
\end{equation}
The Gaussian likelihood and
$\mathbb E[\|\mathbf y-\mathbf A\mathbf s\|^2/N_0]=N_f$
give the normalized MI
\begin{equation}
 \mathcal I=-\beta-\lim_{N\to\infty}\frac1N
    \mathbb E[\log Z(\mathbf y)].
 \label{eq:app_MI_Z}
\end{equation}

Under the RS framework \cite{barbier2018mutual,liuRandomMultiplexing2026}, the R-transform representation of the RS potential is given by
\begin{equation}
 \Psi_\beta(\rho,\tau)=\mathcal I_1(\rho)
  +\int_0^{{\rm snr}\tau} f_{\rm R}(-w)\,{\rm d}w-\rho\tau .
 \label{eq:app_log_EZmu_beta}
\end{equation}
The RS prediction for \eqref{eq:app_MI_Z} is
\begin{equation}
 \mathcal I^{\rm RS}(\beta)
  =\inf_{(\rho,\tau)\in\mathcal G_\beta}\Psi_\beta(\rho,\tau),
 \label{eq:appConstrainedMI}
\end{equation}
where $\mathcal G_\beta$ contains the admissible stationary
points satisfying
\begin{equation}
 \tau=\mathcal I_1'(\rho),\qquad
 \rho={\rm snr}\,f_{\rm R}(-{\rm snr}\tau).
 \label{eq:app_fixed_point}
\end{equation}
Here $\rho\geq0$ and $\mathrm{snr}\tau$ lies in the range of
$f_{\rm S}$ on the negative real axis. The inverse on that
branch gives
\begin{equation}
 \nu=-{\rm snr}\,f_{\rm S}^{-1}({\rm snr}\tau)>0 .
 \label{app:eqStransform}
\end{equation}
By \eqref{eq:f_s} and the R-transform in \eqref{eq:eta_LM},
$\mathcal I_2'(\nu;\beta)=\tau$ and
\begin{equation}
 \tau=\frac{1}{\rho+\nu}.
 \label{eq:app_tau_rho_nu}
\end{equation}
Together with \eqref{eq:app_fixed_point}, these identities
give the conditions in \eqref{eq:rs_fixed_point_set}.

To compare the potential values, we re-express the $\tau$ and $\rho$ by
$\tau(\nu)=\mathcal I_2'(\nu;\beta)$ and
$\rho(\nu)=1/\tau(\nu)-\nu$. Define
\begin{subequations}
\begin{align}
 J(\nu)&=\int_0^{{\rm snr}\tau(\nu)} f_{\rm R}(-w)\,{\rm d}w
          -\rho(\nu)\tau(\nu),
 \label{subeq:rhotau}\\
 K(\nu)&=\mathcal I_2(\nu;\beta)+\log\tau(\nu).
 \label{subeq:I2}
\end{align}
\end{subequations}
Since $\rho(\nu)=\mathrm{snr}\,f_{\rm R}(-\mathrm{snr}\tau(\nu))$,
\begin{equation}
     J'(\nu)=-\rho'(\nu)\tau(\nu)
         =\tau(\nu)+\frac{\tau'(\nu)}{\tau(\nu)}=K'(\nu).
\end{equation}
As $\nu\to\infty$, $\nu\tau(\nu)\to1$ and $\rho(\nu)$ stays
bounded by Lemma~\ref{lemma:maxrho}. The same bound applies to
$\mathrm{snr}\,f_{\rm R}(-w)$ on the inverse branch, thus
$J(\nu)\to0$. Moreover,
\begin{equation}
    K(\nu)=
 \int_0^\infty\log\!\left(1+\frac{{\rm snr}\,x}{\nu}\right)
             {\rm d}F_{\mathbf R,\beta}(x)
 +\log\bigl(\nu\tau(\nu)\bigr)\to0,
\end{equation}
since the integral is bounded by $\gamma(\beta)/\nu$.
Thus $J(\nu)=K(\nu)$ for $\nu>0$, and
\eqref{eq:app_tau_rho_nu} gives
\begin{equation}
 \int_0^{{\rm snr}\tau} f_{\rm R}(-w)\,{\rm d}w-\rho\tau
 =\mathcal I_2(\nu;\beta)-\log(\rho+\nu).
 \label{eq:app_area_to_logdet}
\end{equation}
Substituting this equality into \eqref{eq:appConstrainedMI}
and using the stationary-point correspondence yields
\begin{equation}
 \mathcal I^{\rm RS}(\beta)=
 \inf_{(\rho,\nu)\in\mathcal F_\beta}
 \bigl\{\mathcal I_1(\rho)+\mathcal I_2(\nu;\beta)
                  -\log(\rho+\nu)\bigr\}.
 \label{eq:app_RS_MI_rho_nu}
\end{equation}
This proves
Theorem~\ref{thm:replica_capacity} under the RS assumption.

\section{Proof of Lemma \ref{lem:monotonic_constrainedi}}
\label{app:proof_R_beta}
Along a differentiable fixed-point branch
$(\rho,\nu)\in\mathcal F_\beta$, the stationary
conditions give
\begin{equation}
    \frac{\partial\mathcal G}{\partial\rho}
    =
    \frac{\partial\mathcal G}{\partial\nu}
    =0.
\end{equation}
Therefore, differentiating the normalized RS potential
along the branch yields
\begin{equation}
\begin{aligned}
&\frac{{\rm d}}{{\rm d}\beta}
\frac{\mathcal G(\rho,\nu;\beta)}{\beta} =
-\frac{\mathcal G(\rho,\nu;\beta)}{\beta^2}
+\frac{1}{\beta}
\frac{\partial\mathcal I_2(\nu;\beta)}{\partial\beta}.
\end{aligned}
\label{eq:FP_MI_derivative}
\end{equation}

For the given instantaneous eigenvalue profile, $\mathcal I_2$ can be expressed as
\begin{equation}
\mathcal I_2(\nu;\beta)
=
\log\nu
+
\frac{\beta}{N_f}
\sum_{k=1}^{N_f}
\log\left(
1+\frac{{\rm snr}\lambda_k^2}{\nu}
\right).
\end{equation}
Therefore,
\begin{equation}
\frac{\partial\mathcal I_2(\nu;\beta)}
{\partial\beta}
=
\frac{1}{N_f}
\sum_{k=1}^{N_f}
\log\left(
1+\frac{{\rm snr}\lambda_k^2}{\nu}
\right).
\end{equation}
Substituting this expression and the definition of $\mathcal R$ into \eqref{eq:FP_MI_derivative} yields
\begin{equation}\label{eq:drdbeta}
\frac{{\rm d}\mathcal R}{{\rm d}\beta}
=
-\frac{1}{\beta^2}
\left[
\mathcal I_1(\rho)
-\log\left(1+\frac{\rho}{\nu}\right)
\right].
\end{equation}

It remains to establish the nonnegativity of the term in brackets. By the I-MMSE relationship and the NLM
extrinsic-precision relation in
\eqref{eq:se_nonlinear_ext}, we have \cite{guo2011estimation}
\begin{equation}
\begin{aligned}
\mathcal I_1(\rho)
&=\int_0^\rho m_{\mathcal S}(t)\,{\rm d}t
=\int_0^\rho\frac{1}{t+\nu(t)}\,{\rm d}t\\
&\geq
\int_0^\rho\frac{1}{t+\nu(\rho)}\,{\rm d}t=\log\left(1+\frac{\rho}{\nu(\rho)}\right),
\end{aligned}
\end{equation}
where the inequality follows because $\nu(\rho)$ is nondecreasing. Substituting this inequality into \eqref{eq:drdbeta}, establishes
\[
\frac{{\rm d}\mathcal R}{{\rm d}\beta}\leq0.
\]

For Gaussian signaling, $m_{\mathcal S}(\rho)=1/(1+\rho)$,
such that $\nu(\rho)=1$.
The inequality above thus holds with equality.
Substituting $\mathcal I_1(\rho)=\log(1+\rho)$
and $\nu=1$ into \eqref{eq:rs_potential} yields
\begin{equation}
\frac{\mathcal G(\rho,1;\beta)}{\beta}
=
\frac{1}{N_f}
\sum_{k=1}^{N_f}
\log(1+{\rm snr}\lambda_k^2),
\end{equation}
which is independent of $\beta$.
This completes the proof.

\section{Proof of Proposition~\ref{prop:rs_gap_monotonicity}}
\label{app:rs_gap_monotonicity}

Using the derivative of the normalized RS potential
derived in the preceding subsection, we have
\begin{equation}
\begin{aligned}
    \frac{{\rm d}}{{\rm d}\beta}
    \left(\frac{\Delta_{\rm OAMP}}{\beta}\right)
    =
    \frac{1}{\beta^2}
    \bigg[
        &\mathcal I_1(\rho^\star)
        -\log\left(1+\frac{\rho^\star}{\nu^\star}\right)\\
        &-\mathcal I_1(\rho_1)
        +\log\left(1+\frac{\rho_1}{\nu_1}\right)
    \bigg].
\end{aligned}
\end{equation}
By the NLM fixed-point relation and the I-MMSE
relationship,
\begin{equation}
\begin{aligned}
    &\frac{{\rm d}}{{\rm d}\rho}
    \left[
        \mathcal I_1(\rho)
        -\log\left(1+\frac{\rho}{\nu(\rho)}\right)
    \right]\\
    &\qquad=
    \frac{\rho\nu'(\rho)}
    {\nu(\rho)[\rho+\nu(\rho)]}
    \geq0.
\end{aligned}
\end{equation}
Since $\rho_1\leq\rho^\star$, it follows that
\begin{equation}
    \frac{{\rm d}}{{\rm d}\beta}
    \left(\frac{\Delta_{\rm OAMP}}{\beta}\right)
    \geq0.
\end{equation}
Consequently,
\begin{equation}
\begin{aligned}
    \frac{{\rm d}\Delta_{\rm OAMP}}{{\rm d}\beta}
    &=
    \frac{\Delta_{\rm OAMP}}{\beta}
    +
    \beta\frac{{\rm d}}{{\rm d}\beta}
    \left(\frac{\Delta_{\rm OAMP}}{\beta}\right)\\
    &\geq
    \frac{\Delta_{\rm OAMP}}{\beta}
    \geq0,
\end{aligned}
\end{equation}
which proves \eqref{eq:rs_gap_monotonicity}.

\section{Proof of Proposition~\ref{prop:compression_transition}}
\label{app:phase_transition}

Taking the logarithmic derivative of
\eqref{eq:beta_fixed_point} yields
\begin{equation}
    \frac{\beta'(\rho)}{\beta(\rho)}
    =
    \frac{1}{\rho}
    +
    \frac{m'(\rho)}{m(\rho)}
    -
    \frac{\mathcal Q'(\nu)}{\mathcal Q(\nu)}
    \nu'(\rho),
\end{equation}
where
\begin{equation}
    \nu'(\rho)
    =
    -\frac{m'(\rho)}{m^2(\rho)}-1.
\end{equation}
Evaluating this expression at $\rho=\rho_c$ and
using $\beta'(\rho_c)=0$ gives
\eqref{eq:phase_transition_condition}.
Substituting $\rho_c$ into \eqref{eq:beta_fixed_point}
then yields \eqref{eq:critical_beta}.

We next examine the variation of the RS potential
across the phase-transition boundary.
Substituting the NLM fixed-point relation into the
RS potential and differentiating with respect to
$\rho$ gives
\begin{equation}
\begin{aligned}
    \frac{{\rm d}}{{\rm d}\rho}
    \mathcal I(\rho,\nu(\rho);\beta)
    &=
    \nu'(\rho)
    [\tau_{\rm L}(\nu(\rho);\beta)-m(\rho)]\\
    &=
    \frac{\nu'(\rho)}{\nu(\rho)}
    [\rho m(\rho)-\beta\mathcal Q(\nu(\rho))]\\
    &=
    \frac{\nu'(\rho)\mathcal Q(\nu(\rho))}
    {\nu(\rho)}
    [\beta(\rho)-\beta].
\end{aligned}
\label{eq:potential_derivative_rho}
\end{equation}

Since $\rho_c$ is a nondegenerate local maximizer
of $\beta(\rho)$, the first fixed point jumps to
$\rho_+>\rho_c$ as $\beta$ exceeds $\beta_c$.
There can be no $\rho\in(\rho_c,\rho_+)$ satisfying
$\beta(\rho)>\beta_c$; otherwise, a smaller fixed
point would exist for $\beta$ sufficiently close
to and above $\beta_c$.
Hence,
\begin{equation}
    \beta(\rho)\leq\beta_c,
    \qquad \rho_c<\rho<\rho_+.
\end{equation}
Moreover, $\beta''(\rho_c)<0$ ensures that the
inequality is strict in a right neighborhood
of $\rho_c$.

The condition $\beta'(\rho_c)=0$ also implies
$\nu'(\rho_c)>0$. Otherwise, $\nu'(\rho_c)=0$
would give
\begin{equation}
    \beta'(\rho_c)
    =
    \frac{m(\rho_c)[1-\rho_c m(\rho_c)]}
    {\mathcal Q(\nu_c)}
    >0,
\end{equation}
which contradicts $\beta'(\rho_c)=0$.
Integrating \eqref{eq:potential_derivative_rho}
at $\beta=\beta_c$ therefore gives
\begin{equation}
\begin{aligned}
    &\mathcal I(\rho_c,\nu_c;\beta_c)
    -\mathcal I(\rho_+,\nu(\rho_+);\beta_c)\\
    &=
    \int_{\rho_c}^{\rho_+}
    \frac{\nu'(\rho)\mathcal Q(\nu(\rho))}
    {\nu(\rho)}
    [\beta_c-\beta(\rho)]\,{\rm d}\rho
    >0.
\end{aligned}
\end{equation}

To establish the continuity of the global RS infimum,
choose $\rho_{\max}>\gamma(1)$.
By Lemma~\ref{lemma:maxrho}, all fixed-point SNRs
lie in $[0,\rho_{\max}]$. Since $\beta(0)=0$ and
$\beta(\rho_{\max})>\beta$, the derivative in
\eqref{eq:potential_derivative_rho} ensures that
the minimum of $\mathcal I(\rho,\nu(\rho);\beta)$
over this interval is attained at a fixed point.
Thus,
\begin{equation}
    \mathcal I^{\rm RS}(\beta)
    =
    \min_{0\leq\rho\leq\rho_{\max}}
    \mathcal I(\rho,\nu(\rho);\beta).
\end{equation}
The continuity of the potential on this compact
interval implies the continuity of its minimum
with respect to $\beta$.
Subtracting the common global RS infimum at
$\beta_c$ from the potential values before and after
the transition establishes
\eqref{eq:gap_transition_reduction}.

\section{Proof of Proposition~\ref{prop:rs_gap_bound}}\label{Appendix:B}

Let $X$ have the eigenvalue distribution of $\mathrm{snr}\mathbf R$,
including any mass at zero, and write $\gamma=\mathbb E[X]$.
Since $\tau_{\rm L}=\mathbb E[(\nu+X)^{-1}]$, differentiating
$\rho=1/\tau_{\rm L}-\nu$ gives
\[
    \frac{{\rm d}\rho}{{\rm d}\nu}
    =\frac{\operatorname{Var}[(\nu+X)^{-1}]}{\tau_{\rm L}^2}
    \geq 0.
\]
If $X$ is constant, then $\rho=\gamma$ for all $\nu>0$.
The NLM fixes $\nu$ uniquely, thus $\Delta_{\rm OAMP}=B_1=B_2=0$.

Otherwise, $\rho$ increases strictly to $\gamma$ as $\nu\to\infty$.
Along the LM stationary curve defined by \(\partial\mathcal I/\partial\nu=0\), we can express \(\nu\) as a function of \(\rho\), denoted by \(\nu(\rho)\). By the chain rule, the derivative of the RS potential along this curve reduces to its partial derivative with respect to \(\rho\). Using the I-MMSE relationship, we obtain
\begin{equation}
    \frac{\mathrm d\mathcal I(\rho,\nu(\rho);\beta)}{\mathrm d\rho}
=m_{\mathcal S}(\rho)-\frac{1}{\rho+\nu(\rho)}.
\end{equation}
Since \(\rho_1\) is the smallest fixed-point SNR and \(\rho^\star\) attains the global RS infimum, we have \(\rho_1\leq\rho^\star<\gamma(\beta)\). Consequently,
\begin{equation}
\begin{aligned}
\Delta_{\rm OAMP}
=\int_{\rho_1}^{\rho^\star}
\left[\frac{1}{\rho+\nu(\rho)}-m_{\mathcal S}(\rho)\right]\mathrm d\rho\leq\int_{\rho_1}^{\gamma(\beta)}
\frac{1}{\rho+\nu(\rho)}\mathrm d\rho,
\end{aligned}
\end{equation}
where the inequality follows from the nonnegativity of the MMSE and the positivity of \(1/(\rho+\nu(\rho))\). As $\rho$ increases from
$\rho_1$ to $\gamma$, $1/(\rho+\nu)$ decreases from $\tau_1$
to zero, giving $B_1$.

For $\beta=1$, bounding $1/(\rho+\nu)$ by $1/\rho$ gives
$B_2=\log(\gamma/\rho_1)$. For $0<\beta<1$, Jensen's inequality
applied to the concave function $x/(\nu+x)$ yields
\begin{equation}
\mathcal Q(\nu)
\leq\frac{\gamma}{\beta\nu+\gamma}.
\end{equation}
Combining this inequality with \eqref{eq:instantaneous_rho} gives
\begin{equation}
\rho
\leq
\frac{\beta\nu\gamma}
{\beta\nu+(1-\beta)\gamma},
\end{equation}
which implies, for $\rho<\gamma$,
\begin{equation}
\nu\geq
\frac{(1-\beta)\gamma\rho}
{\beta(\gamma-\rho)}.
\end{equation}
Consequently,
\begin{equation}
\frac{1}{\rho+\nu}
\leq
\frac{\beta(\gamma-\rho)}
{\rho(\gamma-\beta\rho)}.
\end{equation}
Integrating this bound gives $B_2$.

\section{Proof of Proposition~\ref{prop:statistical_beta_fluctuation}} \label{proof_statistic}

For any fixed $\nu>0$, the terms in $\mathcal Q(\nu)$ and their first two derivatives are bounded. Under the i.i.d.\ subcarrier assumption, the empirical LM function and its derivatives converge locally uniformly to their statistical counterparts, with fluctuations of order $N_f^{-1/2}$ at any fixed $\nu>0$.

Consequently, $\beta'(\overline{\rho}_c)$ has fluctuations of the same order, while $\beta''(\rho)$ converges locally uniformly to $\overline{\beta}''(\rho)$. Since $\beta'(\rho_c)=0$, the mean-value theorem gives
\begin{equation}
\rho_c-\overline{\rho}_c
=
-\frac{\beta'(\overline{\rho}_c)}
{\beta''(\widetilde{\rho}_c)},
\end{equation}
where $\widetilde{\rho}_c$ lies between $\rho_c$ and $\overline{\rho}_c$. By the nondegeneracy condition $\overline{\beta}''(\overline{\rho}_c)<0$, the denominator converges in probability to a nonzero constant. Thus, $\rho_c-\overline{\rho}_c$ has order $N_f^{-1/2}$ in probability.

A Taylor expansion around $\overline{\rho}_c$ then yields
\begin{equation}
\begin{aligned}
\beta_c
&=\beta(\overline{\rho}_c)+o_p(N_f^{-1/2})\\
&=\frac{\overline{\beta}_c\overline{\mathcal Q}(\overline{\nu}_c)}
{\mathcal Q(\overline{\nu}_c)}
+o_p(N_f^{-1/2}).
\end{aligned}
\end{equation}
Expanding the denominator around $\overline{\mathcal Q}(\overline{\nu}_c)$ establishes \eqref{eq:beta_c_first_order}. Applying \eqref{eq:statistical_Q_fluctuation} to this expansion yields the asymptotic Gaussian distribution with variance \eqref{eq:beta_c_asymptotic_variance}. This completes the proof.

\bibliographystyle{ieeetr}
\bibliography{all}

\end{document}